\documentclass[twocolumn,trackchanges]{aastex7} %twocolumn

\usepackage{multirow}
\usepackage{array}
\usepackage{booktabs}
\usepackage{amsmath}
\usepackage{graphicx}
\usepackage{multirow}
\newcommand{\q}[1]{\textcolor{red}{#1}}
\newcommand{\y}[1]{\textcolor{orange}{#1}}

\begin{document}

%\title{Template \aastex v7 Article with Examples\footnote{Footnotes can be added to titles}}
\title{Exploring the transverse scale of scattering screens through scintillation of pulsars in globular clusters}

\author[orcid=0009-0009-1205-7294, sname='He']{Qiuyi He}
%\altaffiliation{Kitt Peak National Observatory}
\affiliation{Department of Astronomy, Tsinghua University, 100084 Beijing, People's Republic of China; \href{mailto:qiuyi981022@gmail.com}{qiuyi981022@gmail.com}}
\affiliation{South-Western Institute for Astronomy Research (SWIFAR), \\ Yunnan University, 650500 Kunming, People's Republic of China; \href{mailto:xun@ynu.edu.cn}{xun@ynu.edu.cn}}
\email[show]{qiuyi981022@gmail.com}  

\author[orcid=0000-0003-2076-4510, sname='Shi']{Xun Shi} 
%\altaffiliation{Las Campanas Observatory}
\affiliation{South-Western Institute for Astronomy Research (SWIFAR), \\ Yunnan University, 650500 Kunming, People's Republic of China; \href{mailto:xun@ynu.edu.cn}{xun@ynu.edu.cn}}
\email[show]{xun@ynu.edu.cn}

\author[orcid=0009-0006-4956-8803, sname='Huang']{Yuanshang Huang}
%\altaffiliation{Kitt Peak National Observatory}
\affiliation{South-Western Institute for Astronomy Research (SWIFAR), \\ Yunnan University, 650500 Kunming, People's Republic of China; \href{mailto:xun@ynu.edu.cn}{xun@ynu.edu.cn}}
\email{.} 

\author[orcid=0009-0007-0823-9381, sname='Zhang']{Dandan Zhang}
%\altaffiliation{Kitt Peak National Observatory}
\affiliation{School of Physics and Electronic Information, Dezhou University, Dezhou, Shandong 253023, People's Republic of China}
\email{.}

\author[orcid=0000-0001-7931-0607, sname='Li']{Dongzi Li}
%\altaffiliation{Kitt Peak National Observatory}
\affiliation{Department of Astronomy, Tsinghua University, 100084 Beijing, People's Republic of China; \href{mailto:qiuyi981022@gmail.com}{qiuyi981022@gmail.com}}
\email{.}

\author[orcid=0000-0001-5105-4058, sname='Zhu']{Weiwei Zhu}
%\altaffiliation{Kitt Peak National Observatory}
\affiliation{State Key Laboratory of Radio Astronomy and Technology, National Astronomical Observatories, \\ Chinese Academy of Sciences, Beijing 100101, People's Republic of China}
\email{.}

\author[orcid=0000-0003-3010-7661, sname='Li']{Di Li}
%\altaffiliation{Kitt Peak National Observatory}
\affiliation{Department of Astronomy, Tsinghua University, 100084 Beijing, People's Republic of China; \href{mailto:qiuyi981022@gmail.com}{qiuyi981022@gmail.com}}
\email{.}

%\author{\q{et al.}} 
%\altaffiliation{Las Campanas Observatory}
%\affiliation{.}
%\email{.}

%\author[gname=Savannah,sname=Africa]{S. Africa}
%\affiliation{South African Astronomical Observatory}
%\affiliation{University of Cape Town, Department of Astronomy}
%\email{fakeemail3@google.com}

%\author{River Europe}
%\affiliation{University of Heidelberg}
%\email{fakeemail4@google.com}

%\author[0000-0000-0000-0003,sname=Asia,gname=Mountain]{Asia Mountain}
%\altaffiliation{Astrosat Post-Doctoral Fellow}
%\affiliation{Tata Institute of Fundamental Research, Department of Astronomy}
%\email{fakeemail5@google.com}

%\author[0000-0000-0000-0004]{Coral Australia}
%\affiliation{James Cook University, Department of Physics}
%\email{fakeemail6@google.com}

%\author[gname=IceSheet]{Penguin Antarctica}
%\affiliation{Amundsen–Scott South Pole Station}
%\email{fakeemail7@google.com}

%\collaboration{all}{The Terra Mater collaboration}

\begin{abstract}

Secondary spectrum analysis of pulsar scintillation is a powerful tool for probing the line-of-sight (LoS) positions and effective velocities of scattering screens in the interstellar medium (ISM). 
Single LoS observations cannot adequately measure 
the transverse physical scales of scintillation screens, a constraint essential for revealing the physical nature of the screens.
%However, traditional single-LoS observations struggle to effectively constrain the transverse physical scales of foreground scattering screens. 
Exploiting the dense LoS distribution of globular cluster pulsars, we present a systematic scintillation study of M5, M13, and M15 using observational data from the Five-hundred-meter Aperture Spherical radio Telescope (FAST).
%Leveraging the unique multi-LoS spatial sampling advantage of globular cluster pulsar arrays, we conduct a systematic scintillation investigation of pulsars within the M5, M13, and M15 clusters. 
The highly consistent scintillation arc curvatures among four M5 pulsars indicate a common foreground scattering screen with a transverse angular extent of $> 49''$, while their prominent bandwidth variations reveal a severe transverse gradient in electron density fluctuations on sub-parsec scales.
For M13, two-dimensional autocovariance analysis reveals dual scintillation modes, allowing us to constrain the transverse angular scale of the medium responsible for large-bandwidth scintillation to $\gtrsim 12''$ (potentially $> 30''$) and that for the small-bandwidth mode to $\gtrsim 93''$.
%For M13, two-dimensional autocorrelation analysis reveals dual scintillation modes; we constrain the transverse angular scale of the medium responsible for large-bandwidth scintillation to $\gtrsim 12''$ (potentially $> 30''$), 
%and that for the small-bandwidth mode to $93''$.
%while setting a lower limit of $93''$ for the small-scale structure. 
%The short scintillation timescale of M15A, relative to M15B and M15E, implies stronger local scattering along its LoS.
The shorter scintillation timescale of M15A, relative to M15B and M15E, suggests stronger scattering along its LoS.
By utilizing small-angular-separation pulsar systems to constrain scattering screens, we establish dense pulsar arrays as powerful multi-sightline probes for resolving the transverse spatial structure of the ISM.
%We validate the feasibility of utilizing small-angular-separation pulsar systems to constrain the transverse scales of scattering screens.
%This demonstrates the potential of dense pulsar arrays as multi-beam probes for resolving the transverse spatial structure of the ISM.
% demonstrating the tremendous potential of dense pulsar arrays as multi-beam probes to resolve the three-dimensional structure of the ISM.

\end{abstract}



%%\footnote{\url{http://www.latex-project.org/}}
%%\citep{lamport94} (L. Lamport 1994)
%%\citet{2015ApJ...805...23C}
%%\href{https://aas.org/posts/news/2023/08/aas-open-access-publishing-model-open-transparent-and-fair}{2023 post} 2023 post in \url.
%%\noindent :top space in a paragraph
%%\tt\string :printed letters
%%Long deluxetables should begin with the {\tt\string\startlongtable} command. This initiates a longtable environment.  Authors might have to use {\tt\string\clearpage} to isolate a long table or optimally place it within the surrounding text. http://journals.aas.org/authors/aastex.html

\section{Introduction} 
\label{sec:intro}
Scintillation of pulsar radio signals occurs during their propagation through the ionized interstellar medium (ISM), driven by electron density inhomogeneities \citep{Scheuer68, Rickett69}. 
This phenomenon manifests as characteristic intensity variations in the received signals across time and frequency.
%Scintillation of pulsar radio signals occurs during their propagation through the turbulent ionized interstellar medium (ISM), due to the influence of density inhomogeneities in the interstellar medium \citep{Lyne82, Rickett90, Rickett69}, manifesting as characteristic variations in the intensity of received pulsar signals as functions of time and frequency \citep{Hill05, Ocker24}. 
Meanwhile, scintillation studies have also become a powerful tool for probing the physical properties of the ISM, possessing significant scientific value for understanding the fundamental characteristics of the ISM within the Galaxy, including its turbulent structure and density fluctuations
%distribution 
\citep{Bhat98, Stinebring01, Hill05}. 

The dynamic spectra of pulsar scintillation typically exhibit complex time-frequency structures, characterized by alternating bright and dark fringes as well as irregular intensity variations \citep{Backer75, Cordes86}. 
Current studies of pulsar scintillation primarily employ two complementary analytical methods to investigate the ISM: 
the first method utilizes two-dimensional autocovariance function (2D ACF) analysis of dynamic spectra to measure the scintillation bandwidth ($\Delta \nu_d$) and timescale ($\Delta t_d$),
%the first method involves precise measurement and analysis of scintillation parameters, including decorrelation bandwidth ($\Delta \nu_d$) and scintillation timescale ($\Delta t_d$), 
thereby inferring the scattering strength and degree of anisotropy of the scattering medium \citep[e.g.,][]{CWB1985, Bhat99}; 
the second method applies two-dimensional Fourier transformation (2D FFT) to dynamic spectra to obtain secondary spectra \citep[e.g.,][]{Cordes86, Stinebring01}, through which identification and analysis of parabolic arc structures can achieve spatial localization of discrete scattering screens and constrain their distances and velocities \citep{Reardon19, Main20, Reardon20, Mall22, Yao22, Sprenger22, Zhu23, Liu23, Reardon25, Huang26}.

However, traditional secondary spectrum studies of single pulsar scintillation face a fundamental observational limitation. 
While we can effectively constrain the radial position and distance information of scattering screens along the pulsar's line-of-sight (LoS) \citep{Walker04, Cordes06}, our understanding of the spatial extent of scattering screens perpendicular to the LoS, namely their transverse physical scales, remains extremely limited.
Scattered image sizes obtained from traditional very long baseline interferometry (VLBI) observations (e.g., \citet{Brisken10} measured a primary image of about 16\,AU $\times <$0.5\,AU for PSR B0834+06), 
simultaneous observations with different telescopes (e.g., \citet{Sprenger26} found an image of about 2\,AU $\times$ 0.05\,AU for PSR B1508+55), 
and the annual modulation of secondary spectrum curvature \citep{Reardon20, Sprenger22} all reflect only the AU-scale extent at a specific epoch and frequency. 
Regions far from the LoS cannot form detectable or sufficiently bright images. These methods therefore probe only the local region near the LoS and cannot represent the transverse boundary of the scattering screen itself.
%\q{Complementary VLBI observations can resolve subtle structures within the scattering image of a single pulsar \citep{Brisken10}, but they still cannot probe the macroscopic spatial extent of the screen.}
Multi-source scintillation observations of extragalactic sources by \cite{Wang21} reveal that some scattering screens, such as plasma filaments, have an angular length of $\sim 2^{\circ}$ and an inferred width of $1^{\prime} \sim 4^{\prime}$.
%The spatial sampling provided by individual pulsars is highly localized. 
In single-pulsar scintillation studies, 
even when accounting for the transverse range swept by a pulsar's proper motion over decadal timescales \citep[typically on the order of 1-10$^{3}$ milliarcseconds;][]{Rickett90, Lyne94}, this minuscule sampling scale
%area 
is vastly insufficient to capture the macroscopic scales of the scattering medium. 
%\q{Compared to the limited angular sampling provided by single-pulsar proper motion, multi-sightline scintillation observations can exploit the angular separations between different background sources to probe the transverse structure of scattering screens.}
%Multi-source scintillation observations by \cite{Wang21} reveal that some scattering screens, such as plasma filaments, have a transverse angular extent of $\sim 2^{\circ}$, demonstrating that the ISM contains coherent large-scale structure on degree-scale angular separations. 
%Between these two regimes, observational constraints on the coherence and spatial structure of scattering screens at arcminute-scale transverse angular separations remain largely absent.
%Between these two regimes, the coherence and spatial structure of scattering screens at arcminute-scale transverse angular separations remain to be systematically probed.
In terms of physical scales, spatial correlation analyses based on pulsar scattering data are limited by sample density, only setting an upper limit of 0.15\,kpc, corresponding to the smallest separation scale accessible to the sample, on the dominant scattering correlation scale \citep{He25}. The transverse physical scales of scattering screens remain poorly constrained.
%\q{Meanwhile, covering a large angular extent in multi-LoS observations does not necessarily mean probing a large transverse physical scale.}
%The giant plasma filament spanning $\sim 2^{\circ}$ mentioned above corresponds to a physical scale of only $\sim 0.1$\,pc given its proximity. 
%\q{Converting the angular separation between LoSs into the transverse physical separation at the screen requires determining the LoS distance to the scattering screen.
%Pulsar scintillation arc analysis can constrain this distance.}
%This indicates a significant gap in our understanding at physical scales as well.
To fully characterize the transverse extent of scattering screens, it is necessary to move beyond single-LoS strategies and use closely spaced pulsar pairs at greater distances to probe more distant foreground media, where cross-sampling provided by adjacent LoSs effectively extends the probed transverse physical scale within a limited angular separation.
Distant globular clusters naturally provide the conditions needed to fill this gap.
A single globular cluster region typically harbors multiple pulsars with angular separations usually spanning only a few arcminutes \citep{Camilo05, Pan21}, 
providing optimal spatial scales to constrain the physical properties of the scattering medium via multiple LoS.
Pulsars within the same globular cluster have nearly identical distances and share the collective cluster motion, minimizing the effects of inter-pulsar distance and kinematic differences on curvature comparisons, which makes consistent scintillation arc curvatures strong observational evidence for a common scattering screen.
%far smaller than the beam size of most radio telescopes 
Through systematic comparison and analysis of the scintillation properties, which can differ even among pulsars within the same cluster \citep{Heywood23}, and their correlations among different pulsars within globular clusters, we can directly constrain the transverse physical scales of scattering screens.
%Through systematic comparison and analysis of the scintillation properties and their correlations among different pulsars within globular clusters, we can directly constrain the transverse physical scales of scattering screens. 
The determined transverse scales will guide us in selecting appropriately scaled multi-band survey data for cross-correlation to constrain the structural characteristics of the ISM.
%The determined transverse scales will guide us in selecting appropriately scaled multi-band survey data for cross-correlation, effectively constraining the physical nature of scattering screens and the structural characteristics of the interstellar medium.
\cite{Zhangdd23} inferred a common scattering screen with an angular extent of at least 40.5$^{\prime \prime}$ based on consistent screen parameters between M5A and M5C, providing the first observational evidence of scattering screen coherence probed via pulsar scintillation at sub-arcminute LoS separations. 
Building on this, the present study systematically examines an extensive set of globular cluster pulsar observations to further constrain the transverse scales and spatial variations of the scattering medium by comparing the multi-epoch scintillation properties of different pulsars within the same cluster.
%\cite{Zhangdd23} studied scintillation arcs of two pulsars in the globular cluster M5 (M5A and M5C) and found that they exhibit similar arc curvatures, 
%Although not explicitly interpreted in this context at the time, 
%it constitutes the first observational evidence of scattering screen coherence on arcminute angular scales probed via pulsar scintillation. 
%Building on this, the present study incorporates a larger sample of globular clusters and a multi-epoch dataset to statistically characterize ISM structures at arcminute scales.

This study is based on the Five-hundred-meter Aperture Spherical radio Telescope (FAST) public data archive and conducts a comprehensive analysis of scintillation phenomena in pulsars within all globular clusters. 
We constrain the transverse spatial scales of scattering screens by comparing the correlations of scintillation patterns among different pulsars within the same globular cluster, while simultaneously conducting a systematic search for the existence of scintillation arcs in the secondary spectra of all target globular cluster pulsars. 
Section~\ref{sec:data} provides detailed descriptions of the observational data we use, the data processing procedures, and the relevant theoretical analysis foundations. Section~\ref{sec:Results_discussion} presents the scintillation analysis results for each target cluster, including quantitative characterization of dynamic spectra, secondary spectrum analysis, and corresponding physical interpretations and discussions. We summarize our findings in Section~\ref{sec:conclusion}.

\section{Data and analysis} 
\label{sec:data}

Observations utilizing FAST's L-band 19-beam receiver \citep{Jiang19, Jiang20} have yielded vast amounts of data on globular cluster pulsars \citep{Pan21, Li24.M3, Yin24, Lian25}. 
For this study, we utilize the FAST public archive, which provides an extensive dataset containing nearly 300 observation records (totalling over 460 hours) across more than ten globular clusters \citep{Lifastdata25}.
%Benefiting from the extremely high sensitivity of FAST's L-band 19-beam receiver \citep{Jiang19, Jiang20}, the discovery of large numbers of globular cluster pulsars has been achieved, while also gathering vast amounts of observational data on globular clusters \citep{Pan21, Li24.M3, Yin24, Lian25}. 
%The FAST public archive provides an extensive dataset, containing nearly 300 observation records (totalling over 460 hours) across more than ten globular clusters \citep{Yin25}. 
Extracting useful scintillation signals from these observations is inherently challenging, as globular cluster pulsars are typically extremely distant, yielding exceptionally low flux densities upon reaching Earth \citep{Camilo05}. 
These attenuated individual pulse signals are highly susceptible to being drowned out by background noise. 
The presence of most of these pulsars in binary systems introduces additional complications, their orbital motion induces Doppler shifts that cause phase drifts in the pulses \citep{Hulse75}, severely compromising the signal-to-noise ratio (SNR) of the integrated data.
Given pulsar scintillation studies' critical reliance on high SNR data, we pre-process all observational data to 
select high-SNR observations for our scintillation study.
%further screen usable material.

For the raw data in PSRFITS format generated by FAST observations, we first perform phase folding using the open-source software package {\tt\string DSPSR} \citep{van11}.
The folding process is based on the latest ephemeris parameters provided by the ATNF Pulsar Catalogue ({\tt\string PSRCAT}, version 2.7.0; \citealt{ATNF}) or the timing solutions for the corresponding globular cluster pulsars from recently published literature. 
We set the number of phase bins per period to 128 and the sub-integration time to 15 seconds, aiming to accumulate a sufficient SNR while preserving adequate time resolution.
For the data requiring phase correction, we first select data segments far from the orbital eclipse regions (if any) to measure the times of arrival (ToAs). 
We then utilize the {\tt\string TEMPO2} \citep{Hobbs06} to perform local fitting and parameter updates for the spin frequency and its first derivative, the orbital period, and the epoch of ascending node passage. Subsequently, we refold the data for that specific epoch using the updated, refined ephemeris.
%\q{For M5C, we refine the orbital parameters separately for each observation using the interactive interface of {\tt\string TEMPO2} \citep{Hobbs06}, and refold the data with the updated ephemerides. Visual inspection of pulse phase versus time after refolding reveals no discernible systematic phase drift. Other observations requiring such refinement are not included in the final scintillation analysis.}

\begin{table*}[t!]
    \caption{Observation data SNRs for pulsars in globular clusters M5, M13 and M15 for scintillation analysis. 
    Grey text indicates observations where distinct scintillation features are not resolved in the dynamic spectra, and no significant correlation is observed in the ACF analysis. 
    The superscripts $\downarrow$ and $\uparrow$ denote that clear scintillation features are identified exclusively in the low-frequency (1050 $\sim$ 1150 \,MHz) or high-frequency (1300 $\sim$ 1450 \,MHz) bands, respectively. 
    Italicized text indicates that the ACF fitting results for that observation suggest the presence of two distinct scintillation modes.
    Asterisks denote observations where local timing solutions were updated to correct for phase drifts. %Dates are observation start dates in Beijing Time (UTC+8) and MJDs are UTC midpoints rounded to the nearest integer.
    MJDs are observation start times in Coordinated Universal Time (UTC) rounded to the nearest integer, and dates are the corresponding start dates in Beijing Time (UTC+8).
    }
    \begin{tabular*}{\textwidth}{@{\extracolsep{\fill}}ccccccccc}
        \toprule
        Globular Clusters & Date & MJD & Observation Length (s) & \multicolumn{5}{c}{Signal-to-noise Ratio (SNR)} \\
        \midrule
        & &  & &M5A  & M5B  & M5C  & M5D & M5E\\ 
        \midrule[0.3pt]
        \multirow{8}{*}{M5} & 20191211 & 58828 & 14400 & 263.68 & 151.39 & $^*$177.53 & 73.84$^\downarrow$ & \textcolor{black!40}{36.21} \\
         & 20200106 & 58854 & 14400 & 567.61 & 168.51$^\uparrow$ & $^*$114.79 & \textcolor{black!40}{17.45} & \textcolor{black!40}{43.69} \\
         & 20220205 & 59615 & 14400 & 475.48 & \textcolor{black!40}{46.36} & $^*$77.71 & \textcolor{black!40}{17.79} & 56.83$^\downarrow$ \\
         & 20220207 & 59617 & 13832 & 265.72 & \textcolor{black!40}{107.66} & $^*$54.82 & \textcolor{black!40}{27.26} & 47.76$^\downarrow$ \\
         & 20220211 & 59621 & 7200 & 260.99 & \textcolor{black!40}{72.99} & $^*$75.53 & \textcolor{black!40}{18.39} & \textcolor{black!40}{17.15} \\
         & 20220216 & 59626 & 7200 & 448.05 & \textcolor{black!40}{54.51} & $^*$36.99 & \textcolor{black!40}{16.24} & 143.21 \\
         & 20220329 & 59667 & 1860 & 104.70$^\uparrow$ & 34.75$^\uparrow$ & $^*$108.75 & \textcolor{black!40}{9.46} & \textcolor{black!40}{14.06} \\
         & 20230820 & 60176 & 8400 & 96.33 & 85.43$^\downarrow$ & $^*$76.79 & \textcolor{black!40}{18.85} & \textcolor{black!40}{26.94} \\
        \midrule[0.5pt]
        & &  & &M13A  & M13B  & M13C  & M13D & \\ 
        \midrule[0.3pt]
        \multirow{10}{*}{M13} & 20190828 & 58723 & 3600 & 1023.22 & 89.05$^\downarrow$ & 392.57 & \textcolor{black!40}{66.58} & \\
        & 20210821 & 59447 & 4020 & 249.13 & 67.45$^\downarrow$ & 204.15 & $^*$114.37 & \\
        & 20211012 & 59499 & 4020 & 207.84 & $^*$101.51$^\downarrow$ & 426.73 & \textcolor{black!40}{36.85} & \\
        & 20220720 & 59780 & 4020 & 258.54 & \textcolor{black!40}{62.31} & 117.95 & $^*$153.30 & \\
        & 20230228 & 60003 & 5400 & 1707.36 & $^*$161.06 & 110.15 & \textcolor{black!40}{49.30} & \\
        & 20230423 & 60057 & 5400 & 1253.11 & $^*$174.80 & 86.62 & $^*$150.31 & \\
        & 20230723 & 60149 & 5400 & 245.69 & 123.78 & 112.28$^\uparrow$ & \textcolor{black!40}{$^*$41.00} & \\
        & 20240723 & 60515 & 4140 & \textit{1266.37} & \textcolor{black!40}{60.64} & 103.50 & \textit{209.76} & \\
        & 20240830 & 60552 & 14550 & $^*$287.17 & \textcolor{black!40}{$^*$98.76} & 530.51 & $^*$148.35 & \\
        & 20240926 & 60579 & 8775 & 2070.05 & \textcolor{black!40}{48.38} & 308.31 & \textcolor{black!40}{$^*$74.62} & \\
        \midrule[0.5pt]
        & &  & &M15A  & M15B  &  & M15D & M15E \\ 
        \midrule[0.3pt]
        \multirow{12}{*}{M15} & 20191109 & 58796 & 4800 & 1018.55 & 183.06 & & \textcolor{black!40}{56.98} & \textcolor{black!40}{77.71} \\
        & 20200902 & 59095 & 10680 & 710.87 & 154.79 & & \textcolor{black!40}{93.63} & \textcolor{black!40}{55.33} \\
        & 20200925 & 59118 & 14400 & 1496.72 & 256.75 & & \textcolor{black!40}{69.65} & 105.93$^\uparrow$ \\
        & 20201221 & 59204 & 16200 & 1177.06 & 270.02 & & \textcolor{black!40}{99.03} & \textcolor{black!40}{65.86} \\
        & 20221119 & 59902 & 6600 & 768.04 & 167.00 & & \textcolor{black!40}{44.30} & \textcolor{black!40}{80.60} \\
        & 20221220 & 59933 & 10200 & 1010.52 & 253.82 & & \textcolor{black!40}{127.37} & \textcolor{black!40}{89.59} \\
        & 20230120 & 59964 & 10200 & 1655.26 & 220.02 & & \textcolor{black!40}{65.53} & \textcolor{black!40}{83.18} \\
        & 20230715 & 60140 & 3000 & 603.22 & 99.66 & & \textcolor{black!40}{63.40} & \textcolor{black!40}{90.82} \\
        & 20231024 & 60241 & 12000 & 723.14 & 294.14 & & \textcolor{black!40}{99.32} & 49.80$^\uparrow$ \\
        & 20231206 & 60284 & 13560 & 1844.78 & 100.58$^\downarrow$ & & \textcolor{black!40}{78.52} & 86.42$^\downarrow$ \\
        & 20231219 & 60297 & 15840 & 704.26 & 238.57 & & \textcolor{black!40}{87.97} & 114.15$^\downarrow$ \\
        & 20241027 & 60610 & 18120 & 1582.55 & 431.69 & & \textcolor{black!40}{84.48} & \textcolor{black!40}{76.16} \\
        \bottomrule
    \end{tabular*}
    \label{tab:snr}
\end{table*}

\begin{figure*}[t!]
    \centering
	\includegraphics[width=\linewidth]{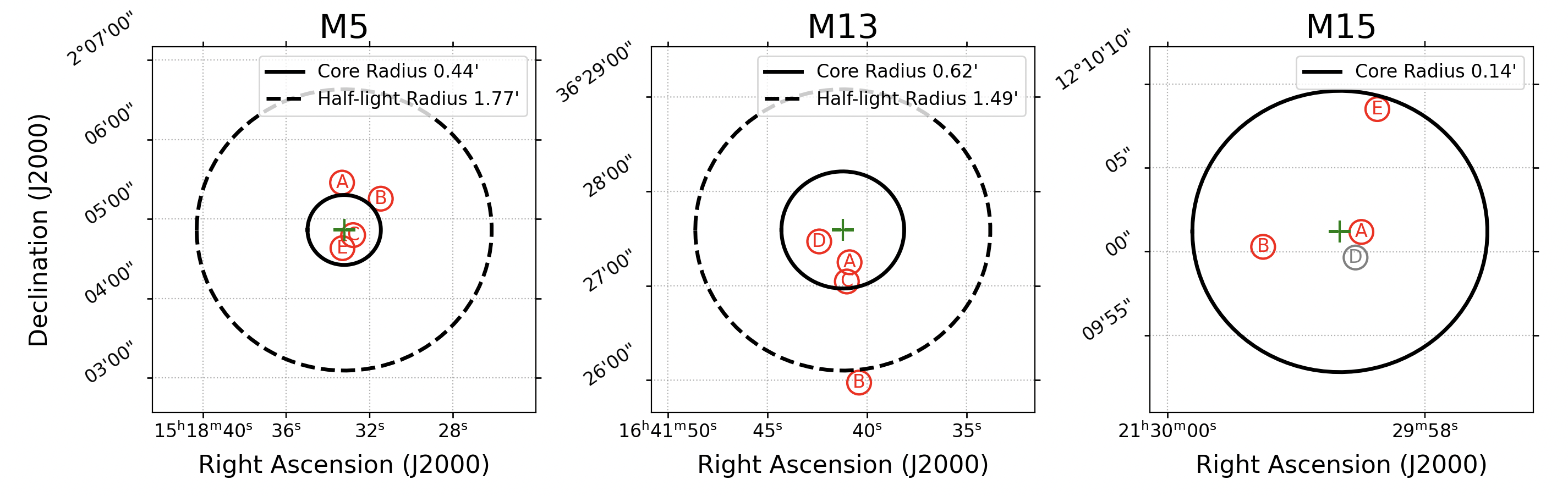}
	\caption{Spatial distribution of the pulsars studied in this work within the globular clusters M5 (left), M13 (center), and M15 (right).
	The solid and dashed circles represent the core radius and half-light radius of each cluster, respectively, with the cluster centers marked by green crosses. These structural parameters are adopted from \cite{Harris96}. Pulsar positions are obtained from \cite{Zhang23, Wang20.M13pos, Wu24}. Note that M15D is highlighted in gray, as no significant scintillation structure is resolved in its data.}
	\label{fig:dis}
\end{figure*}

Based on the pre-processed data, 
%we utilize the {\tt\string PSRCHIVE} software package to calculate the SNR for each observation \citep{van12}. 
we collapse each observation across all frequency channels and integration times to produce a one-dimensional mean pulse profile. 
Using the standard phase algorithm in {\tt\string PSRCHIVE} \citep{van12}, we calculate the SNR--defined as the ratio of the integrated flux in the on-pulse region to the standard deviation of the off-pulse noise--as the primary benchmark for identifying high-quality epochs.
We notice that the SNR of the same pulsar varies significantly across different observation epochs. This variation cannot be fully explained by differences in observing conditions alone and is most likely affected by flux modulation due to refractive scintillation.
%To balance signal quality with the need for multi-sightline spatial sampling, we establish the following selection criteria:
%an SNR $>$ 80 is set as the baseline threshold for high-quality signals, 
%and giving priority to observational data containing the maximum number of simultaneously detectable pulsars within the same observing epoch. 
To balance signal quality with the need for multi-sightline spatial sampling, we establish an SNR $>$ 80 as the baseline threshold for high-quality signals. Additionally, we prioritize observing epochs that contain the maximum number of simultaneously detectable pulsars.
Once high-quality epochs meeting these criteria are selected, to maximize the utilization of spatial correlation, all detectable pulsars within those epochs are collectively included in the analysis sample.
Based on these selection criteria, only M5, M13, and M15 yield high-quality observational epochs with sufficient high-SNR detections. 
We therefore select a subset of pulsars in these three globular clusters for our scintillation studies, with their SNRs detailed in Table~\ref{tab:snr}.
%High-quality observational epochs are selected for a subset of pulsars within the globular clusters M5, M13, and M15 for the scintillation studies, with their SNRs detailed in Table~\ref{tab:snr}.
The spatial distribution of these pulsars within their host globular clusters is illustrated in Figure~\ref{fig:dis}.
%We select high-quality observational epochs for a subset of pulsars within the globular clusters M5, M13, and M15 for the scintillation studies, their SNRs are detailed in Table~\ref{tab:snr}.
%Because the wideband L-band observations from FAST often contains radio frequency interference (RFI) that is difficult to eliminate completely, truncating the full band into several relatively ``clean" narrow sub-bands for independent analysis is a standard and high-confidence processing method in current pulsar scintillation studies \citep{Yao21, Yao22, Ocker24}. 
%Accordingly, in this study, we extract the low-frequency band (1050 $\sim$ 1150 MHz) and the high-frequency band (1300 $\sim$ 1450 MHz) of the observational data for independent research.
FAST wideband L-band observations often contain residual radio frequency interference (RFI). To mitigate this, we truncate the full band into narrower sub-bands for independent analysis \citep{Yao21, Yao22, Ocker24}. We extract a low-frequency band (1050 $\sim$ 1150 MHz) and a high-frequency band (1300 $\sim$ 1450 MHz).

\vspace{0.6em}
\noindent\textbf{\textbullet~M5}
\vspace{0.6em}

We utilize the timing solutions from \cite{Zhang23}. 
For M5C, which resides in a compact binary system, we independently fit parameters for each epoch to correct for severe Doppler phase drifts.
Binary orbital dynamics affect the scintillation features. The short orbital period of M5C ($P_b \approx 0.087$ days) produces a high transverse orbital velocity. This shortens the scintillation timescale and reveals clear diffractive scintillation scintles even at low SNRs (e.g., SNR $\approx 37$).
Observations of M5B with high SNRs (e.g., SNR $> 100$) fail to resolve clear structures.

\vspace{0.6em}
\noindent\textbf{\textbullet~M13}
\vspace{0.6em}

We utilize the timing solutions from \cite{Wang20.M13pos}. 
To eliminate phase drifts caused by large epoch spans, we apply minor timing adjustments when necessary to precisely align the pulse profiles. 
Subsequent SNR analysis indicates that only four pulsars, M13A--D, meet the threshold for scintillation analysis and are thus retained as the final sample.

\vspace{0.6em}
\noindent\textbf{\textbullet~M15}
\vspace{0.6em}

Based on the latest survey results by \cite{Wu24}, we select the six pulsars (M15A, B, D, E, F, and H) with the highest detection rates as the initial sample for phase folding. 
Subsequent analysis indicates that the SNRs of M15F and M15H are low. We retain only M15A, B, D, and E as the effective analysis sample.

\subsection{Dynamic and Secondary Spectra}
\label{subsec:Secondary_Spectra}

Propagating through the ISM, pulsar signals experience multipath propagation induced by electron density fluctuations. 
Electromagnetic waves traversing distinct trajectories interfere at the observer, yielding a dynamic spectrum $I(t, \nu)$ characterized by pronounced temporal and spectral fluctuations \citep{Rickett90, Narayan92}.
%Dictated by the Kirchhoff diffraction theory, this dynamic spectrum represents the squared modulus of the coherently superposed radiation fields across all LoS scattering paths \citep{Cordes98, Sprenger21}.

%To extract the dynamic spectrum $I(t, \nu)$ from raw observations, we first process the data using the {\tt\string PSRCHIVE} package for dedispersion \citep{van12}. 
%By integrating the signals across all frequency and time channels and applying Gaussian smoothing, we obtain the average pulse profile. 
%To accurately isolate the signal, we employ an iterative method for phase binning -- regions below 60\% of the local median are defined as the off-pulse baseline, phase intervals where the intensity exceeds the baseline median by more than 5\% of the peak-to-baseline difference are identified as the on-pulse region, and transition regions between the two are excluded to eliminate edge effects.
%Off-pulse bins were initially selected as those with smoothed intensities below the median of the smoothed profile. To identify a more complete set of off-pulse bins, the data were divided into two equal segments along both the frequency and time axes. For each segment, a mean profile was computed, smoothed, and bins falling below the 60th percentile were added to the off-pulse set. Due to the random nature of noise, different data subsets yield slightly different sets of bins below the threshold; by taking the union of all selected bins across iterations, a more comprehensive coverage of the true baseline region is achieved.
To extract the dynamic spectrum $I(t,\nu)$, we dedisperse the selected observations using {\tt\string PSRCHIVE} \citep{van12} and apply Gaussian smoothing to the mean pulse profile.
Off-pulse bins are initially selected as those below the median of the smoothed profile.
The data are then divided into two equal segments along both the frequency and time axes.
For each segment, a mean profile is computed and smoothed, and bins below its 60th percentile are added to the off-pulse set.
The union of these selections provides a more complete estimate of the off-pulse region.

For each time-frequency pixel, we calculate the off-pulse mean, standard deviation, and coefficient of variation.
Each of these three metrics is centered on its median and divided by three times its robust standard deviation estimated from the Gaussian-scaled median absolute deviation (MAD), with both quantities evaluated over the full time-frequency array.
We then add one to each standardized metric, set any remaining negative values to zero, and sum the three metrics to obtain the composite RFI index $R$.
Pixels above the 70th percentile of $R$ are excluded when constructing the average pulse template.
%For the off-pulse regions, we calculate the mean, standard deviation, and coefficient of variation, normalizing them using the median and median absolute deviation (MAD). 
%These metrics are combined into a composite RFI index, and pixels 
%exceeding the 70\% of this index 
%above the 70th percentile of the RFI-index distribution are masked. 
%For the on-pulse regions, data points with intensities exceeding ten times the average pulse template are flagged as outliers and removed. 
On-pulse samples are flagged if their off-pulse-subtracted intensities exceed both ten times the corresponding template value and ten times the mean on-pulse template intensity.
Flagged samples are excluded from the on-pulse mean only when there are at most two in a time-frequency pixel.
Subsequently, the raw dynamic spectrum $I(t, \nu)$ is derived by subtracting the mean off-pulse intensity from the mean on-pulse intensity within each time-frequency unit. 
For all observations, the final analysis mask initially flags pixels above the 88th percentile of $R$, evaluated over the full dynamic spectrum before sub-band selection, together with pixels having non-finite intensities.
%The flagged set is expanded by taking its union with a binary closing of the same set.
We expand the mask by binary closing while retaining all originally flagged pixels.
Finally, the masked RFI pixels are filled using the mean intensity of the valid pixels within the corresponding processing region.
%local mean of the valid data, and the time-averaged intensity is subtracted from each frequency channel to correct for the instrumental bandpass response. 
%As previously mentioned, the heavily contaminated 1.15 to 1.3\,GHz frequency band is completely excised.

With the cleaned dynamic spectrum obtained, we calculate the relative intensity fluctuations,
%we convert its intensities into the modulation index form, 
$\Delta I/\langle I \rangle=(I-\langle I \rangle)/\langle I \rangle$, to resolve the interference pattern. 
Here, $\langle I \rangle$ is the mean intensity of the filled dynamic spectrum over time and frequency within the corresponding processing region, evaluated before mean subtraction.
%We apply a Hanning window to prevent spectral leakage and implement a factor of four zero-padding to improve sampling resolution.
%We apply a Hanning window to prevent spectral leakage 
We apply a Hann taper to the outer 5\% at each end of the time and frequency axes to reduce spectral leakage,
and implement a factor of four zero-padding to obtain finer sampling in Fourier space without increasing the intrinsic resolution.

After performing the two-dimensional Fourier transform (2D FFT) and taking its squared modulus, we obtain the secondary spectrum of pulsar scintillation, $S(f_D, \tau)$. 
The conjugate variables of this spectrum are the geometric time delay $\tau$ and the Doppler shift $f_D$. 
Applying the small-angle scattering approximation \citep{Stinebring01, Walker04}, a scattering path deviating from the LoS by an angle $\boldsymbol{\theta}$ introduces:
\begin{equation} 
\begin{split}
&\tau = \frac{d_{\rm eff} |\boldsymbol{\theta}|^2}{2c}, \\
&f_{D} = \frac{\nu}{c} \boldsymbol{V_{\rm eff}} \cdot \boldsymbol{\theta},
\end{split}
\label{eq:tau_fd_theta} 
\end{equation}
where $\nu$ is the observing frequency, and $c$ is the speed of light. 
The parameter $d_{\mathrm{eff}}= \frac{1-s}{s} \cdot d_{\mathrm{psr}}$ is the effective distance, where $s$ is the fractional distance of the scattering screen from the pulsar relative to the total distance between the pulsar and the observer.
The effective velocity $\boldsymbol{V_{\rm eff}} = \frac{1-s}{s} \cdot \boldsymbol{V_{\rm psr}} - \frac{1}{s} \boldsymbol{V_{\rm scr}} + \boldsymbol{V_{\rm obs}}$, representing the relative motions of the pulsar, the scattering screen, and the observer projected onto the observer's plane \citep{Cordes06, Sprenger21}.

Consequently, the energy distribution resulting from the interference between the primary unscattered image and a scattered image at an angle $\boldsymbol{\theta}$ follows a parabola in the secondary spectrum, known as the scintillation arc:
\begin{equation} 
\label{eq:3parabola} 
    \tau = \eta f_D^2 .
\end{equation}
The parabolic curvature $\eta$ is determined by the geometric parameters and the relative velocities of the system:
\begin{equation}
\label{eq:3eta1} 
\eta = \frac{c d_{\rm eff}}{2 \nu^2 \boldsymbol{|V_{\rm eff}|}^2 \cos^2\alpha},
\end{equation} 
where $\alpha$ is the angle between the major scattering axis and the effective velocity vector $\boldsymbol{V_{\rm eff}}$.
After computing the secondary spectra using 2D FFT, we normalize the Doppler coordinates to a common reference frequency of 1500\,MHz to facilitate comparison of arc curvatures between the two sub-bands.

Previous analyses of secondary spectra for pulsars such as M13A by \cite{Zhangdd23} demonstrate that the measurement uncertainties for the scintillation arc curvatures of globular cluster pulsars can reach 20\%--25\%. 
%Given the faint power of certain scintillation arcs in our data, forcing an algorithmic fit is highly susceptible to distortion. 
%The primary objective of this study is to constrain the transverse angular scales of the scattering screens through multi-pulsar comparisons, rather than to precisely determine their absolute LoS distances. 
%Therefore, for secondary spectra exhibiting scintillation arcs, we adopt a strategy of overplotting visually best-fit reference parabolas to extract reference curvatures that characterize the scattering geometry. 
Because this study includes more faint pulsars with lower SNRs, we fit the power profiles along the $f_D$ direction in narrow delay slices using Gaussian functions. We then determine the arc curvature based on the variation of the peak position with delay.
The specific procedure is detailed in Appendix~\ref{A}. 
Given these measurement uncertainties, we focus on the consistency of curvatures among multiple pulsars to test the possibility of a common scattering screen.
We use the arithmetic mean of the valid high- and low-frequency curvature estimates to plot the reference parabolas in Secondary Spectra (Figures~\ref{fig:M5_results} -- \ref{fig:M15_results} and Appendix~\ref{B}). 
%Given the large measurement uncertainties, we do not independently fit the scattering screen distances in this study. For the conversion from transverse angular scales to physical scales, we still adopt the scattering screen distances given by \cite{Zhangdd23}.
When converting the measured transverse angular scales into physical dimensions, we directly adopt the LoS distances to the foreground scattering screens of M5 and M13 previously measured by \cite{Zhangdd23}.

\subsection{Two-dimensional autocovariance function}
\label{subsec:2D_ACF}

When pulsar signals are weak or heavily scattered, the parabolic arcs in the secondary spectrum are often obscured by background noise. 
In such cases, the 2D ACF serves as a more robust statistical tool to directly measure the characteristic scales of scintillation -- the scintillation bandwidth ($\Delta\nu_d$) and the scintillation timescale ($\Delta t_d$) \citep{Cordes86, Gwinn98, Nimmo25}. 
We compute the 2D ACF using the normalized intensity fluctuations, $\delta I = \Delta I / \langle I \rangle$, corresponding to normalization of the intensity autocovariance by $\langle I \rangle^2$. 
This definition can be expanded to show its direct relationship with the normalized second moment of the raw intensity \citep[e.g.][]{Pradeep25}:
\begin{equation}
\begin{split}
{\rm ACF}(\Delta t, \Delta\nu) &= \langle \delta I_1 \cdot \delta I_2 \rangle = \frac{\langle \Delta I_1 \Delta I_2 \rangle}{\langle I \rangle^2} \\
&= \frac{\langle I_1 I_2 \rangle - \langle I \rangle^2}{\langle I \rangle^2} = \frac{\langle I_1 I_2 \rangle}{\langle I \rangle^2} - 1.
\end{split}
\label{eq:acf_def}
\end{equation}

%Based on the Wiener-Khinchin theorem, we apply an inverse 2D FFT to the secondary spectrum to obtain the ACF \citep{Coles10}. 
Based on the Wiener-Khinchin theorem, 
we compute the 2D ACF independently from the dynamic spectrum by applying the same tapering and zero-padding and taking the inverse 2D FFT of the resulting power spectrum \citep{Coles10}. The ACF is then normalized by the total number of unpadded samples.
At zero lag ($\Delta t=0, \Delta\nu=0$), the theoretical value of the ACF corresponds to the normalized variance of the intensity fluctuations, which defines the square of the scintillation modulation index, $m^2 = \sigma_{\rm scint}^2 / \langle I \rangle^2$, where $\sigma_{\rm scint}^2$ is the variance of the intensity fluctuations purely induced by interstellar scintillation, and $\langle I \rangle$ represents the mean intensity \citep{Rickett90, Narayan92}. 
However, the measured total variance in the observational data includes an additional, uncorrelated contribution from the receiver thermal noise, denoted as $\sigma_{\rm noise}^2$ \citep{Cordes86.acf}.
Therefore, the observed zero-lag ACF can be expressed as:
\begin{equation}
\label{eq:3ACF_m2}
{\rm ACF}(0,0) = \frac{\sigma_{\rm scint}^2 + \sigma_{\rm noise}^2}{\langle I \rangle^2} = m^2 + \frac{\sigma_{\rm noise}^2}{\langle I \rangle^2}.
\end{equation}
This noise term manifests as a sharp, Dirac-like ``noise spike'' at the origin. 
To accurately extract the pure scintillation variance (the squared scintillation modulation index $m^2$), this zero-lag point must be excluded during subsequent model fitting.

In previous studies, various models have been employed to parameterize the central peak of the 2D ACF \citep{Gwinn98}, with common fitting profiles including two-dimensional elliptical Gaussian \citep{Gupta94, Bhat99}, Gaussian \citep{Liu22}, Lorentzian \citep{Turner24, Nimmo25, Pradeep25}, and exponential functions \citep{Turner24}.
%\y{(their time--exponential, frequency--Lorentzian)} 
%However, when the interstellar medium follows a Kolmogorov turbulence spectrum, the resulting diffraction pattern produces an exceptionally sharp, non-Gaussian ``spike'' near the origin of the ACF \citep{Reardon19, Reardon23, Wang25}. 
%Compared to smooth Gaussian or Lorentzian profiles, exponential models exhibit significantly higher sensitivity and are better equipped to characterize such features. 
%We test several widely-used empirical models to fit the observational data. 
%Because the exponential model yields the optimal fit to the data profile, we adopt this exponential decay model to extract the scintillation parameters.
%Consequently, this study universally adopts the exponential decay model to extract the scintillation parameters.
After comparing different fitting windows and alternative empirical models, we adopt exponential decay functions because they better reproduce the observed ACF profiles.
%We adopt exponential decay functions as empirical fitting models for the one-dimensional ACF slices to estimate the characteristic scintillation bandwidths and timescales.

We extract 1D slices along the frequency-lag axis ($\Delta t = 0$) and time-lag axis ($\Delta\nu = 0$) \citep{Reardon19, Liu22, Zhangdd23, Wang24}. 
The slices are independently fitted using exponential decay functions:
\begin{equation}
\begin{split}
	{\rm ACF}(0, \Delta\nu) &= A_\nu \exp\left(-\left|\frac{\Delta\nu}{\Delta\nu_d / \ln 2}\right|\right), \\
    {\rm ACF}(\Delta t, 0) &= A_t \exp\left(-\left|\frac{\Delta t}{\Delta t_d}\right|\right),
\end{split}
\label{eq:acf_freq_time}
\end{equation}
where $A_\nu$ and $A_t$ represent the correlation amplitudes. 
The parameters $\Delta\nu_d$ and $\Delta t_d$ denote the characteristic scintillation bandwidth and timescale, respectively. 
$\Delta\nu_d$ is defined as the half-width at half-maximum (HWHM) of the frequency-lag ACF, whereas $\Delta t_d$ represents the $A_t/e$ width of the time-lag ACF.

\begin{figure}[t!]
    \centering
    \includegraphics[width=0.48\textwidth]{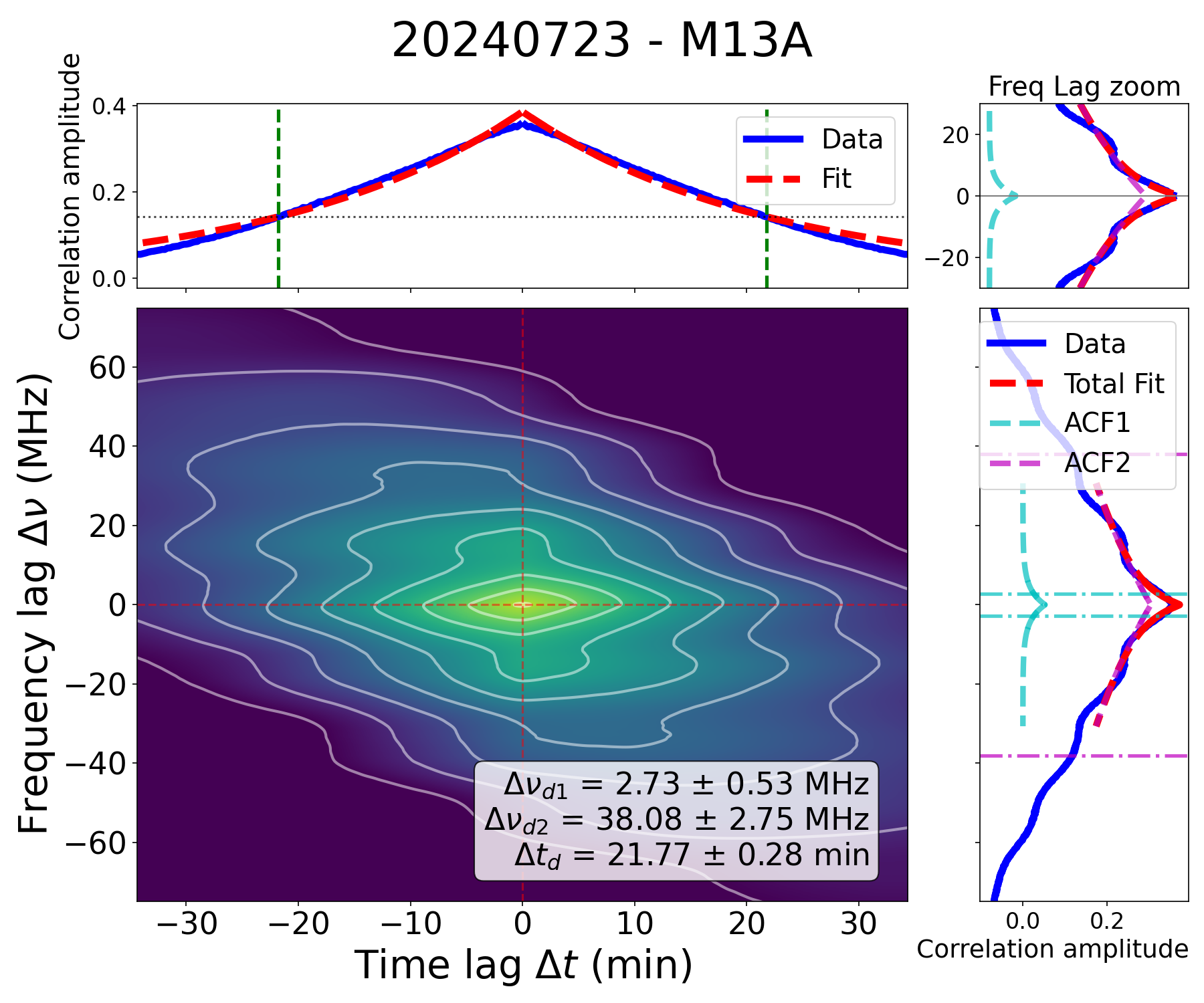} \\
    \includegraphics[width=0.48\textwidth]{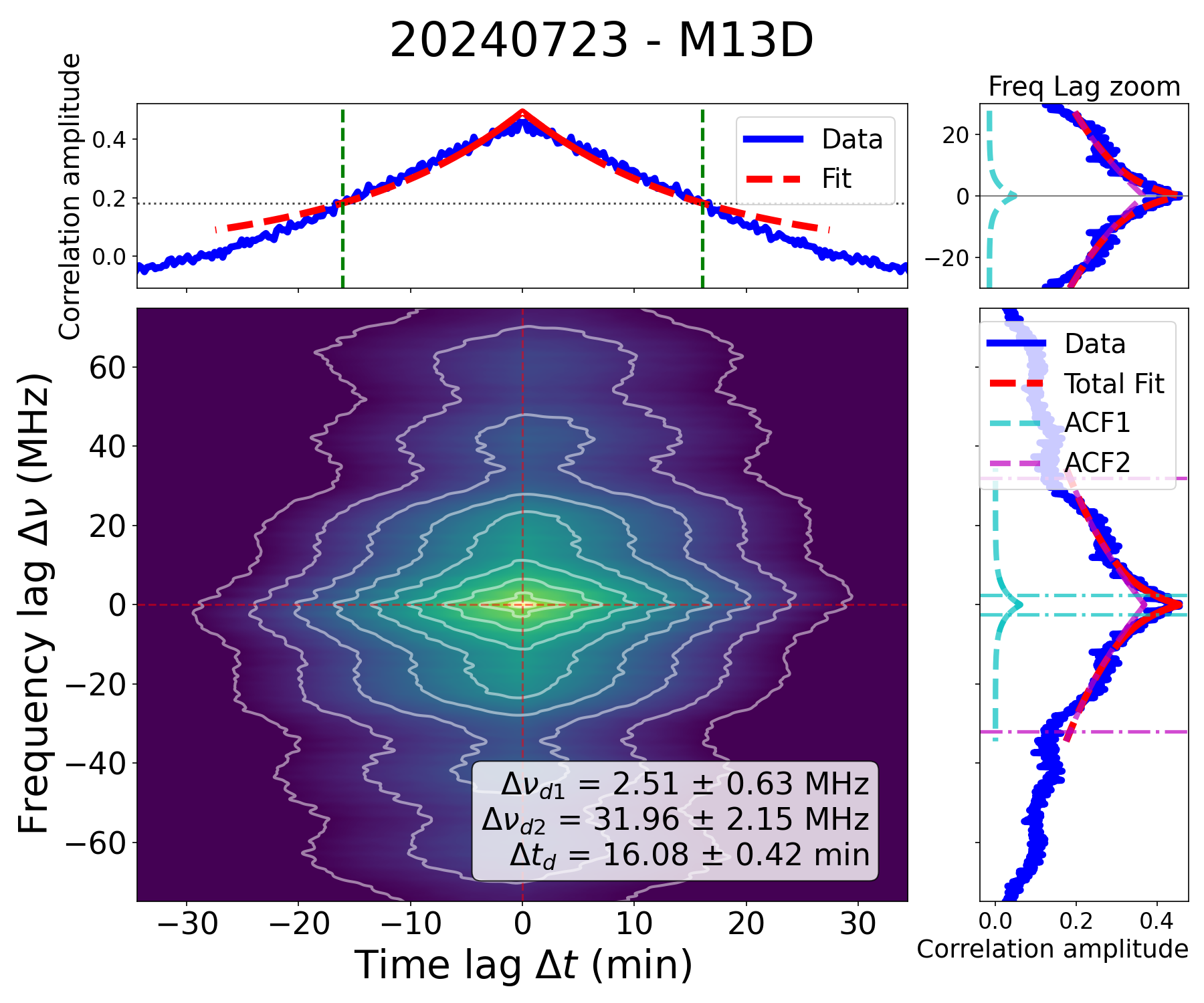}
    \caption{2D ACFs of the scintillation dynamic spectra for pulsars M13A (top) and M13D (bottom) observed on 20240723, exhibiting distinct dual-scintillation patterns. The central panels show the 2D ACF maps as functions of time lag and frequency lag, including both positive and negative lags.
    The top panels show the 1D time-lag slices at zero frequency lag ($\Delta \nu = 0$) fitted with a single exponential model. The blue solid lines represent the data, the red dotted lines indicate the best-fit curves, and the green dashed lines mark the derived scintillation timescales ($\Delta t_d$). 
    The right-hand panels display the 1D frequency-lag slices at zero time lag ($\Delta t = 0$) fitted with a dual-exponential model. The top-right insets present zoomed-in views of the frequency-lag slices within the $-30 \sim 30$\,MHz range. The cyan and magenta solid lines illustrate the two independent model components, with their corresponding scintillation bandwidths denoted by the dashed lines of the same colors.}
    \label{fig:2screen_M13_acf}
\end{figure}

During the fitting process, to eliminate the bias introduced by the aforementioned noise spike at the origin, we exclude the zero-lag data points from the analysis. 
Given that the long-lag tails of the ACF are highly susceptible to measurement noise, we implement a dynamic fitting window strategy. 
We initially estimate the characteristic lag scale, $L_{\rm char}$, defined as the coordinate where the ACF amplitude decays to half its peak value ($A_\nu/2$ for the frequency-lag axis) or to $1/e$  of its peak value ($A_t/e$ for the time-lag axis). 
Then we dynamically vary the truncation length of the fitting window within the range of $1.2 L_{\rm char}$ to $2.5 L_{\rm char}$ and iteratively perform least-squares fitting. 
We select the fit that minimizes the adopted parameter-uncertainty measure and report the corresponding error for the selected window and model as a fitting uncertainty.
%We select the fit that yields the minimum relative parameter error, as derived from the covariance matrix, as our definitive parameter estimate.

The frequency-lag slices of the 2D ACF for certain observational data (M13A and M13D observed on 20240723, see Figure~\ref{fig:2screen_M13_acf}) exhibit a composite morphology characterized by a narrow spike superimposed on a broad base. 
This morphology cannot be parameterized by a single exponential model, suggesting the coexistence of two scattering structures with distinctly different characteristic scales along the LoS.
To process data exhibiting such dual-scintillation patterns, we expand our analytical approach based on the multi-screen scattering framework investigated by \cite{Nimmo25} and \cite{Pradeep25}. When the LoS traverses multiple statistically independent scattering screens, the total received intensity modulation is the product of the modulations from the individual screens.
By rearranging equation~\ref{eq:acf_def}, we know that $1 + \mathrm{ACF} = \langle I_1 I_2 \rangle / \langle I \rangle^2$. Therefore, the total autocovariance function, ${\rm ACF_{total}}$, and the independent ACFs of each screen, ${\rm ACF}_n$, satisfy $1+\mathrm{ACF}_{\mathrm{total}}=\prod\limits_{n=1}^{N}(1+\mathrm{ACF}_n)$, where $N$ is the number of statistically independent screens and $n$ indexes the screens.
For a two-screen model ($N=2$), this expands to:
\begin{equation}
\label{eq:3two_screen_acf}
\mathrm{ACF}_{\mathrm{total}} = \mathrm{ACF}_1 + \mathrm{ACF}_2 + \mathrm{ACF}_1 \cdot \mathrm{ACF}_2.
\end{equation}
%Based on this physical model, we fit the observational data exhibiting a composite morphology using a dual-exponential strategy.
We fit the composite frequency-lag ACFs using two exponential components.
%\q{, retaining their product term in the numerical fit.}
The independent components are defined as follows:
\begin{equation}
\begin{split}
\mathrm{ACF_1}(0, \Delta \nu) &= A_1\exp\left(-\left|\frac{\Delta\nu}{\Delta\nu_{d1}/\ln2}\right|\right), \\
\mathrm{ACF_2}(0, \Delta \nu) &= A_2\exp\left(-\left|\frac{\Delta\nu}{\Delta\nu_{d2}/\ln2}\right|\right).
\end{split}
\label{eq:3ACF_0_nu1_nu2}
\end{equation}
No distinct narrow and broad components are resolved in the time-lag ACF, which we therefore describe with a single exponential and an effective scintillation timescale.
%For our fitted amplitudes, the product term $A_1 \cdot A_2$ is negligible compared with $A_1 + A_2$, so $A_\nu=m^2\simeq A_1+A_2$.
%Where $A_1 + A_2 = A_\nu$, which corresponds to the total modulation index $m^2$ defined in equation~\ref{eq:3ACF_m2}.
%The components $\mathrm{ACF_1}(0, \Delta \nu)$ and $\mathrm{ACF_2}(0, \Delta \nu)$ represent the independent scintillation contributions from the small-scale and large-scale interstellar medium structures, respectively.
%confirms

\section{Results and discussion} 
\label{sec:Results_discussion}

\subsection{M5} 
\label{subsec:M5}

The globular cluster M5 (NGC 5904) has not yet undergone core collapse, providing a relatively stable dynamical environment for its internal pulsar systems \citep{Harris10, Miocchi13}. 
We select the isolated pulsar M5A and the binary systems M5B, M5C, and M5E within this cluster.
Due to its low mean flux density at 1.25\,GHz (approximately 0.017\,mJy) \citep{Zhang23}, the SNR of pulsar M5D predominantly falls below the threshold required for scintillation analysis. Consequently, we exclude it from subsequent analyses.

\begin{figure*}[t!]
    \centering
	\includegraphics[width=0.85\linewidth]{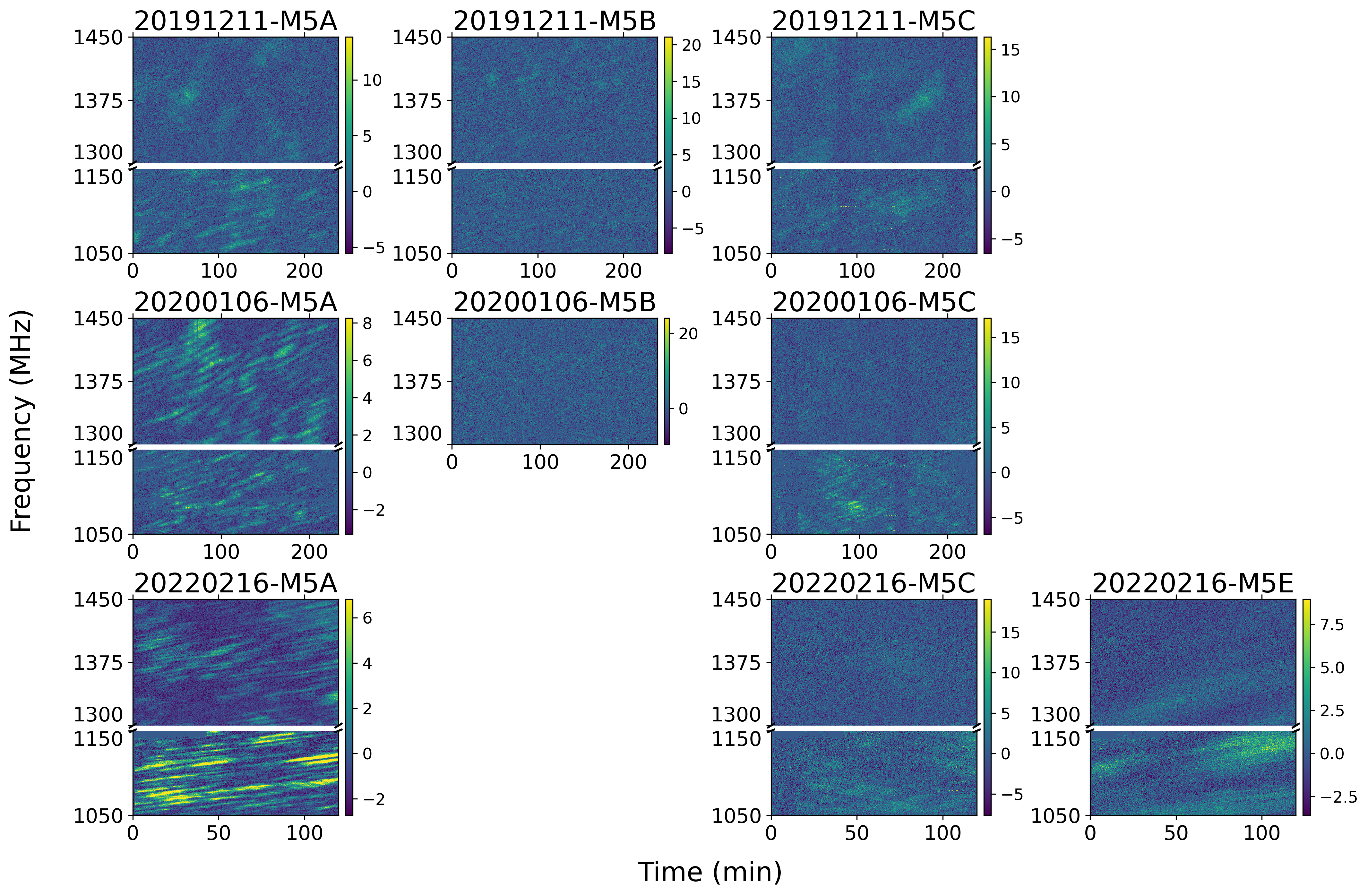} \\
	\includegraphics[width=0.85\linewidth]{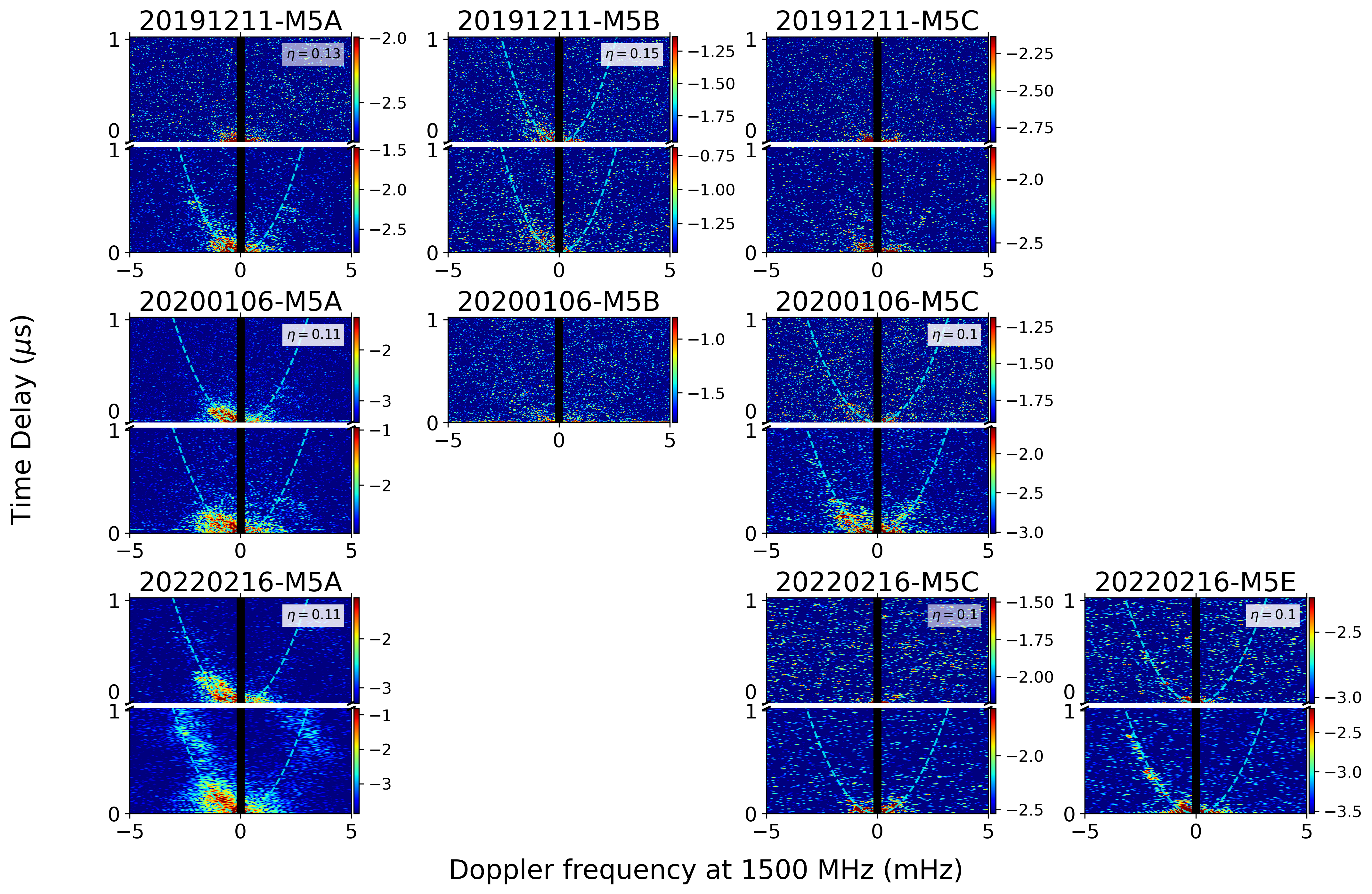} 
	\caption{Dynamic spectra (Top) and secondary spectra (Bottom) of M5A, M5B, M5C, and M5E in M5 on 20191211, 20200106, and 20220216.
	Complete dynamic and secondary spectra for the remaining epochs are presented in Appendix~\ref{B}.
	%The top and bottom sections display the results derived from the high-frequency and low-frequency observation bands, respectively. 
	Top: The horizontal axis represents observing time (min), and the vertical axis represents observing frequency (MHz), the color scale illustrates the normalized flux density fluctuations. 
	Bottom: The corresponding secondary spectra, where the horizontal axis denotes the Doppler shift $f_D$ (mHz) and the vertical axis denotes the time delay $\tau$ ($\mu$s).
	Scintillation arcs are detected for the first time in M5B and M5E, with curvatures similar to those in M5A and M5C. 
	Inverted arclets and diffuse power in M5A suggest substantial spatial variations in electron-density fluctuation strength within the screen.}
	\label{fig:M5_results}
\end{figure*}

The top panels of figure~\ref{fig:M5_results} display the dynamic spectra of four pulsars (M5A, M5B, M5C, and M5E) in the globular cluster M5 %across various observing epochs from 2019 to 2023. 
for selected observing epochs, with the full dataset presented in Appendix~\ref{B}.
With the highest flux density in the sample, pulsar M5A exhibits clearly resolved diffractive scintillation speckles in almost all observing epochs.
Although pulsar M5C has a lower flux density than M5A, it similarly displays clear scintillation structures across the epochs. 
Pulsar M5C resides in a compact binary system with a short orbital period ($\sim$ 2 hours), classifying it as a ``black widow'' pulsar system. Consequently, its dynamic spectra reveal distinct periodic signal absences, referred to as binary eclipse regions \citep{Hessels07}.
Due to their weaker intrinsic emission, the scintillation speckles of pulsars M5B and M5E are clearly observed only during epochs with high sensitivity or enhanced scintillation gain. Consequently, they yield a smaller effective sample size compared to M5A and M5C.
Comparing different pulsars on the same observing date reveals a high degree of consistency in their scintillation morphologies. 
%This phenomenon suggests that the emission from these pulsars is predominantly influenced by a common scattering screen along the LoS toward the cluster.

\begin{table*}[t!]
    \centering
    \caption{Measured scintillation parameters of pulsars in the globular cluster M5. The table lists the scintillation bandwidths ($\Delta \nu_d$) and timescales ($\Delta t_d$) for pulsars M5A, M5B, M5C, and M5E across different observing dates and two frequency bands. The bottom two rows present the weighted averages of the scintillation parameters for each pulsar. Their uncertainties are formal errors derived from the individual fitting uncertainties and do not include epoch-to-epoch scatter. Parentheses give fitting uncertainties in the corresponding last digits.}
    \label{tab:M5_td_taud}
    \setlength{\tabcolsep}{0pt}      
    \begin{tabular*}{\linewidth}{@{\extracolsep{\fill}}cccccccccc}
        \toprule
        Date & Frequency & \multicolumn{2}{c}{M5A} & \multicolumn{2}{c}{M5B} & \multicolumn{2}{c}{M5C} & \multicolumn{2}{c}{M5E} \\
        \cmidrule(lr){3-4} \cmidrule(lr){5-6} \cmidrule(lr){7-8} \cmidrule(lr){9-10}
       &(MHz) & $\Delta \nu_d$ (MHz) & $\Delta t_d$ (min) & $\Delta \nu_d$ (MHz) & $\Delta t_d$ (min) & $\Delta \nu_d$ (MHz) & $\Delta t_d$ (min) & $\Delta \nu_d$ (MHz) & $\Delta t_d$ (min) \\
         \midrule
    \multirow{2}{*}{20191211} 
    & 1300--1450 & $10.87(37)$ & $9.59(45)$ & $1.88(23)$ & $4.18(48)$ & $10.33(24)$ & $12.92(43)$ & -- & -- \\
    & 1050--1150 & $2.17(5)$ & $4.96(13)$ & $0.75(16)$ & $2.32(48)$ & $1.85(32)$ & $9.72(37)$ & -- & -- \\
    \addlinespace[5pt]
    \multirow{2}{*}{20200106} 
    & 1300--1450 & $2.95(8)$ & $2.00(70)$ & $1.11(41)$ & $2.32(48)$ & $1.62(52)$ & $4.27(79)$ & -- & -- \\
    & 1050--1150 & $1.52(7)$ & $3.84(14)$ & -- & -- & $2.12(15)$ & $5.36(18)$ & -- & -- \\
    \addlinespace[5pt]
    \multirow{2}{*}{20220205} 
    & 1300--1450 & $2.14(5)$ & $2.88(20)$ & -- & -- & $12.47(59)$ & $8.90(77)$ & -- & -- \\
    & 1050--1150 & $1.26(4)$ & $1.99(11)$ & -- & -- & $1.75(18)$ & $4.11(28)$ & $2.76(35)$ & $4.98(93)$ \\
    \addlinespace[5pt]
    \multirow{2}{*}{20220207} 
    & 1300--1450 & $1.81(22)$ & $2.30(13)$ & -- & -- & $4.71(43)$ & $9.57(118)$ & -- & -- \\
    & 1050--1150 & $0.70(7)$ & $1.44(14)$ & -- & -- & $4.12(43)$ & $4.91(37)$ & $2.60(44)$ & $6.65(138)$ \\
    \addlinespace[5pt]
    \multirow{2}{*}{20220211} 
    & 1300--1450 & $2.69(5)$ & $3.60(13)$ & -- & -- & $9.98(52)$ & $7.25(51)$ & -- & -- \\
    & 1050--1150 & $1.13(6)$ & $1.83(16)$ & -- & -- & $9.24(16)$ & $10.08(44)$ & -- & -- \\
    \addlinespace[5pt]
    \multirow{2}{*}{20220216} 
    & 1300--1450 & $2.95(6)$ & $4.18(18)$ & -- & -- & $7.86(86)$ & $12.26(162)$ & $10.75(39)$ & $15.98(65)$ \\
    & 1050--1150 & $1.45(9)$ & $4.46(16)$ & -- & -- & $3.81(16)$ & $6.35(33)$ & $9.96(17)$ & $14.51(30)$ \\
    \addlinespace[5pt]
    \multirow{2}{*}{20220329} 
    & 1300--1450 & $3.45(113)$ & $3.45(20)$ & $4.12(96)$ & $4.17(50)$ & $10.26(330)$ & $5.73(114)$ & -- & -- \\
    & 1050--1150 & -- & -- & -- & -- & $6.67(135)$ & $5.87(38)$ & -- & -- \\
    \addlinespace[5pt]
    \multirow{2}{*}{20230820} 
    & 1300--1450 & $0.92(9)$ & $2.38(38)$ & -- & -- & $9.45(82)$ & $15.45(207)$ & -- & -- \\
    & 1050--1150 & $0.79(7)$ & $1.72(17)$ & $0.80(40)$ & $2.39(40)$ & $4.96(34)$ & $9.46(100)$ & -- & -- \\
    \midrule
    & 1300--1450 & $2.49(3)$ & $3.30(7)$ & $1.80(20)$ & $3.54(28)$ & $8.59(17)$ & $9.50(26)$ & $10.75(39)$ & $15.98(65)$ \\
    & 1050--1150 & $1.36(2)$ & $2.90(5)$ & $0.76(15)$ & $2.36(31)$ & $4.19(8)$ & $6.03(11)$ & $7.94(14)$ & $13.33(28)$ \\
    \bottomrule
    \end{tabular*}
\end{table*}

Table \ref{tab:M5_td_taud} presents the detailed results derived from the 2D ACF analysis of the dynamic spectra for pulsars M5A, M5B, M5C, and M5E, with the weighted mean scintillation parameters for each source listed in the bottom row. 
The isolated pulsar M5A and the binary system M5B demonstrate highly consistent scintillation parameters. 
In contrast, M5C and M5E exhibit relatively broader scintillation bandwidths and longer scintillation timescales.

Figure~\ref{fig:M5_results} presents the secondary spectra to reveal the physical origin of this discrepancy. 
For observations exhibiting clear parabolic structures, we overplot auxiliary parabolas and derive their respective curvature parameters.
We report the first detection of clear scintillation arcs in the observations of M5B and M5E. The M5E data from 20220216 displays distinct arc features, providing direct evidence for the existence of a thin scattering screen along this LoS.
We detect clearly resolved inverted arclets in the secondary spectrum of M5A (particularly in epoch 20220205; see Appendix~\ref{B}).

%Our results demonstrate that the secondary spectrum curvatures of these four pulsars are highly consistent ($\eta \approx 0.1$\,s$^{3}$).
%These values are consistent with the 1100\,MHz measurements of M5A and M5C reported by \cite{Zhangdd23} across four epochs (MJD 58828, 58854, 59113, and 59626) when scaled to our observing frequency.
%%and in excellent agreement with the fitting results of \cite{Zhangdd23}. 
%This implies that the signals from all four pulsars are modulated by a common scattering screen located at the same physical distance. 
%We adopt the screen distance of 4.0\,kpc derived by \cite{Zhangdd23}. In our sample, the maximum angular separation between M5A and M5E is $49.48''$ \citep{Zhang23}. These parameters indicate that the lower limit of the transverse physical scale for the scattering screen along this LoS is approximately 0.96\,pc.

Our scintillation arc curvatures measured for M5A and M5C across multiple epochs, when scaled to our observing frequency, are consistent with the 1100\,MHz measurements reported by \cite{Zhangdd23} across four epochs (MJDs 58828, 58854, 59113, and 59626). 
Limited by lower flux densities and observational SNRs, clear scintillation arcs are detected in only one epoch for M5B and M5E, and their curvatures are also consistent with our measurements for M5A and M5C. 
%These four pulsars reside within the same globular cluster, sharing the same distance and collective cluster motion. 
%Combined with the geometric constraints from previous work, our observational 
Together with the similarities in scintillation morphology, these curvature comparisons provide strong support for the interpretation that all four LoSs are modulated by a common foreground scattering screen.
%These results provide strong support for the interpretation that all four LoSs are modulated by a common foreground scattering screen.
%Because these four pulsars reside within the same globular cluster, sharing the same distance and collective cluster motion, these observational results, combined with the geometric constraints from previous work, provide strong support for the interpretation that all four LoSs are modulated by a common foreground scattering screen. 
We adopt the screen distance of 4.0\,kpc derived by \cite{Zhangdd23} through multi-epoch curvature modeling, and take the maximum LoS separation of 49.48$^{\prime\prime}$ between M5A and M5E \citep{Zhang23} as a lower limit on the transverse angular extent of the scattering screen, corresponding to a transverse physical scale lower limit of approximately 0.96\,pc.

Building on this result, we investigate whether the significant differences in scintillation parameters originate from the orbital motion of the binary systems.
Pulsars M5B, M5C, and M5E reside in binary systems, meaning their effective velocities theoretically incorporate an orbital velocity component that varies with orbital phase. 
To evaluate the potential impact of binary orbital motion on the effective transverse velocity, we estimate their characteristic projected orbital velocity scales.
We calculate these values using the binary parameters of M5 pulsars measured by \cite{Zhang23} and the equation $v_\mathrm{orb}=2\pi x_p c/P_b$, where $x_p$ represents the projected semi-major axis in light-seconds, and $P_b$ is the orbital period \citep{Blandford76, Damour86}. 
We use a circular-orbit approximation, in which this quantity corresponds to the LoS orbital velocity semi-amplitude.

The calculated characteristic projected orbital velocity scales for M5B, M5C, and M5E are 9.69\,km/s, 14.39\,km/s, and 22.89\,km/s, respectively. 
These values are negligible compared to the bulk transverse velocity of the M5 globular cluster \citep[approximately 380 $\pm$ 80\,km/s,][]{Baumgardt19}.
Assuming moderate orbital inclinations, we neglect the orbital contributions as a first-order approximation.

Furthermore, based on the relationship $\Delta t_d\propto\sqrt{\Delta\nu_d}/V_\mathrm{eff}$ \citep{Rickett90, Cordes98}, we calculate the normalized effective velocity parameter $\sqrt{\Delta\nu_d}/\Delta t_d$ for the four pulsars. 
The resulting values are 0.44, 0.36, 0.34, and 0.21, respectively.
%This indicates that the differences in scintillation parameters among the sources are not driven by variations in dynamical velocities.
These values are of the same order of magnitude, consistent with comparable effective transverse velocities under similar scattering geometries.

Based on this analysis, we infer that the primary scattering screen toward M5 is inhomogeneous, featuring a non-uniform transverse distribution of the density fluctuation strength ($C_n^2$). 
%The outskirts pulsars M5A and M5B 
The pulsars M5A and M5B in the cluster outskirts
experience strong scattering (narrow bandwidths), suggesting their LoSs intersect regions of high density fluctuations. 
M5C and M5E, which are closely spaced near the cluster core, display weaker scattering, corresponding to regions with relatively weak density fluctuations.

To quantitatively characterize the spatial variations of the density fluctuation strength, we use the relationship between the scintillation bandwidth $\Delta \nu_d$ and the scattering measure $\mathrm{SM}=\int C_n^2dl$, defined as the LoS integral of the electron density fluctuations \citep{Lambert00, Cordes02}. 
According to the thin-screen strong scattering theory, $\mathrm{SM}\propto\Delta\nu_d^{-5/6}$  \citep{Narayan92, Lambert00}. 
We select pulsars M5A and M5C, which represent distinct scattering strengths and possess the most extensive observational data, for comparative analysis. 
%Calculations based on the measured bandwidths yield consistent SM ratios across the high- and low-frequency observations, at 2.83 and 2.57, respectively.
Using the weighted-mean bandwidths, we estimate approximate SM ratios of about 2.8 and 2.6 in the high- and low-frequency bands, respectively.
%Calculations using their measured bandwidths yield an estimated SM ratio of approximately 2.3. 
%This indicates that on a sub-parsec transverse scale ($< 1$\,pc), the integrated density fluctuation strength of the interstellar medium varies by more than a factor of two.
This suggests substantial variations in the integrated strength of electron-density fluctuations on sub-parsec transverse scales ($< 1$\,pc).
Such variations reveal a non-uniform distribution of the ionized medium characterized by sharp transverse gradients in density fluctuations. 
These gradients may stem from local high-density structures, leading to pronounced spatial fluctuations in the electron density across different LoSs.
%Such a striking variation strongly implies the presence of high-density filamentary structures or turbulent clumps within the ionized foreground medium of M5, leading to severe spatial fluctuations in the electron density across different LoSs.

%We detect clearly resolved inverted arclets in the secondary spectrum of M5A (particularly in epoch 20220205).
The inverted arclets detected in M5A may
%Physically, these inverted arclets 
originate from the interference between signal paths scattered by discrete, high-electron-density substructures distributed within the scattering screen \citep{Walker04, Hill05}. 
This feature suggests that the dominant scattering screen along this LoS is not a uniform continuous turbulent medium, but rather harbors localized dense substructures.

\subsection{M13} 
\label{subsec:M13}

\begin{figure*}[t!]
    \centering
	\includegraphics[width=0.85\linewidth]{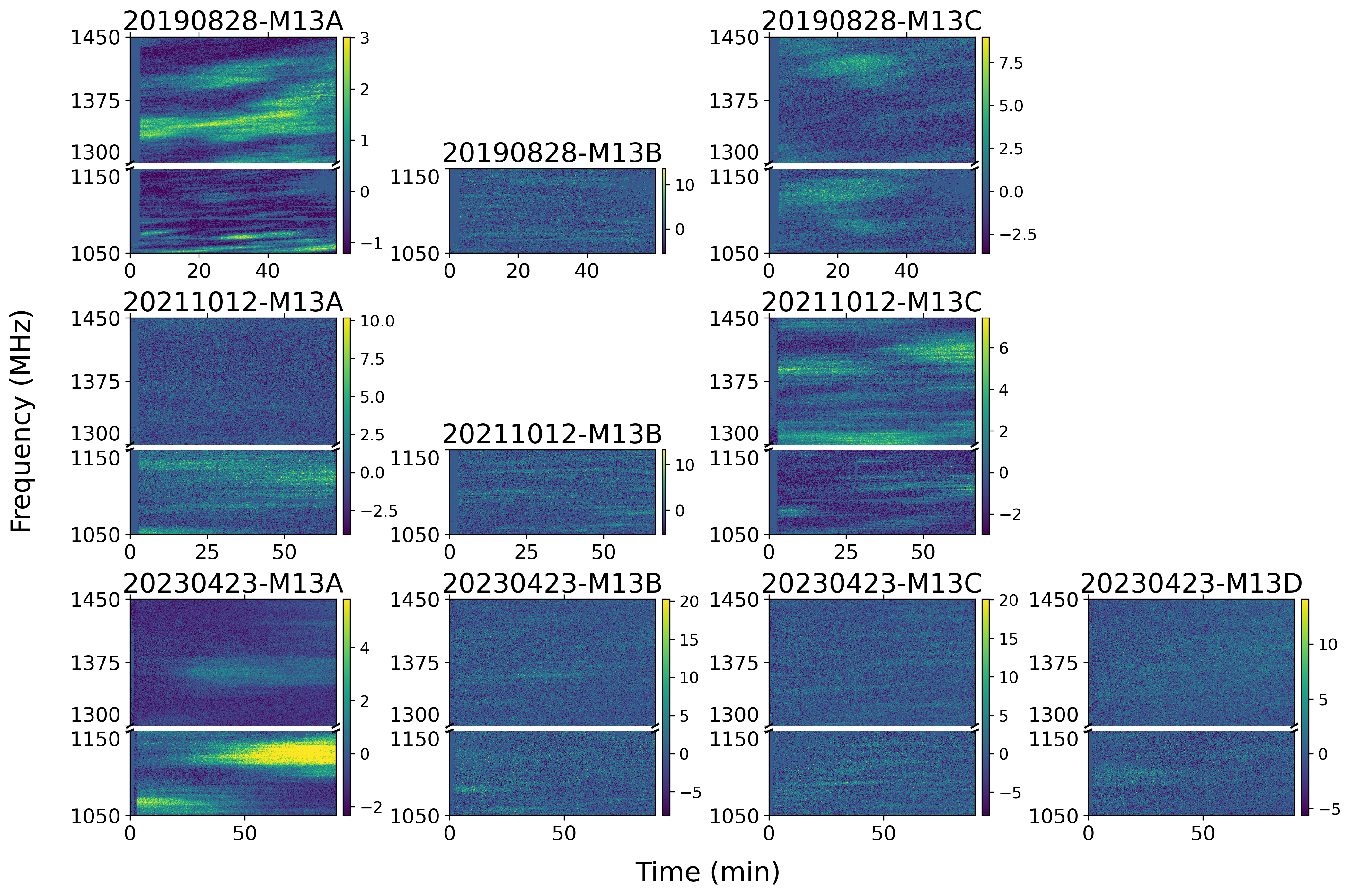} \\
	\includegraphics[width=0.85\linewidth]{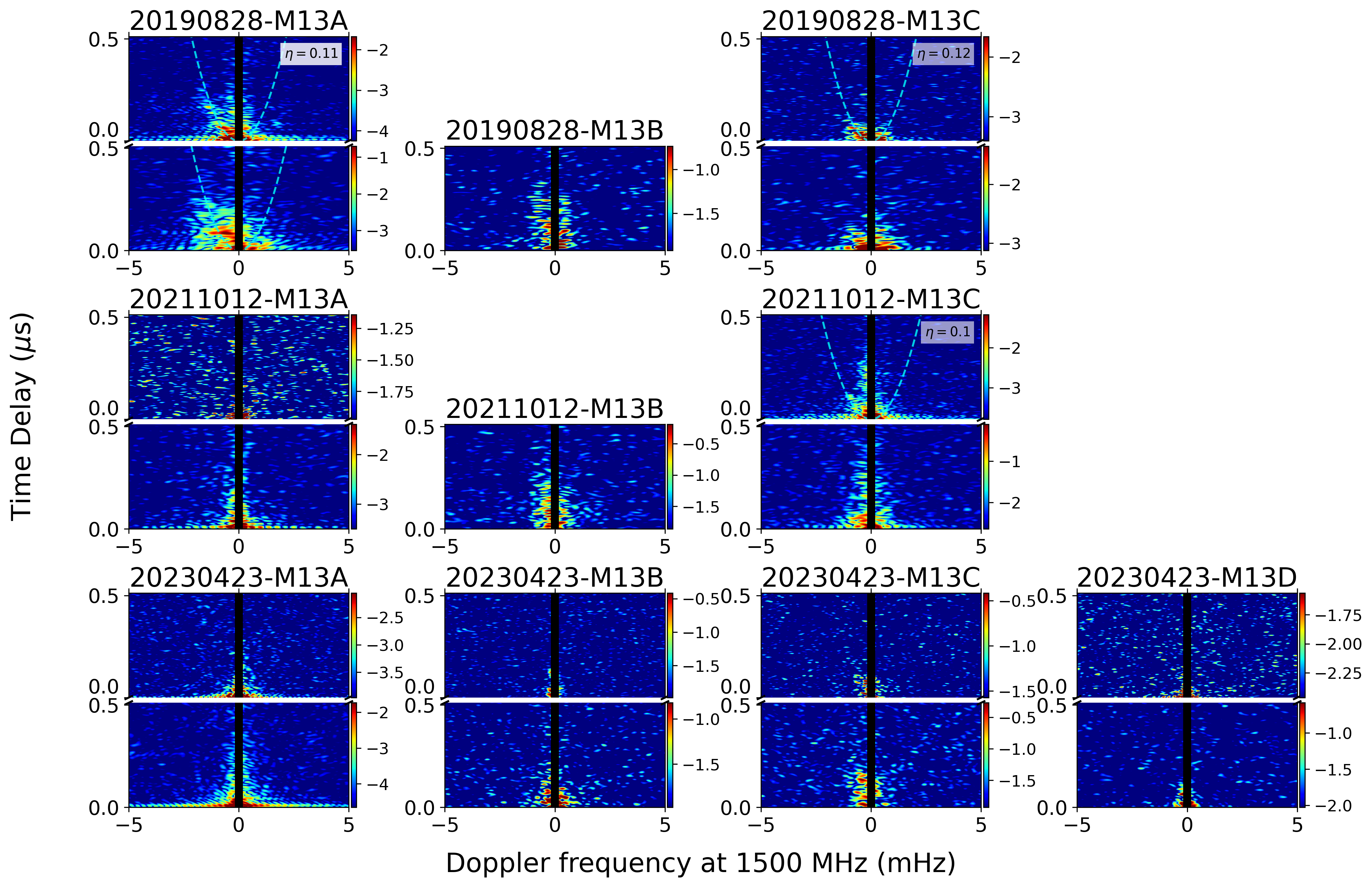} 
	\caption{Dynamic spectra (Top) and secondary spectra (Bottom) of M13A, M13B, M13C, and M13D on 20190828, 20211012, and 20230423. Axis and color-bar definitions are as in Figure~\ref{fig:M5_results}.
	Complete dynamic and secondary spectra for the remaining epochs are presented in Appendix~\ref{B}.
	The dynamic spectra exhibit small-bandwidth and large-bandwidth scintillation modes.
	A scintillation arc is detected in M13C for the first time.
	Arc detections are accompanied by prominent large-bandwidth scintillation enhancements.}
	\label{fig:M13_results}
\end{figure*}

The globular cluster M13 (NGC 6205), located in the constellation of Hercules, lies at a distance of approximately 7.1 kpc from Earth \citep{Harris96}. 
The top panels of Figure~\ref{fig:M13_results} present the dynamic spectra of four pulsars (M13A -- M13D) within this cluster. These pulsars exhibit clear diffractive scintillation patterns.
% which universally exhibit elongated, stripe-like scintillation speckles stretched along the time axis. 
Notably, during the observations of M13A and M13D on 20240723 (Fig.~\ref{fig:2screen_M13_acf}), we capture distinct dual-bandwidth scintillation features, characterized by narrow-band fine stripes (small-bandwidth mode) superimposed on prominent ``large patchy'' enhancements (large-bandwidth mode). 
We decouple these two discrete scintillation scales using a two-screen model (Table~\ref{tab:M13_td_taud}).

\begin{table*}[t!]
    \centering
    \caption{Measured scintillation parameters of pulsars in the globular cluster M13. 
    %Data dominated by small-bandwidth scintillation mode and large-bandwidth scintillation mode are indicated by $\natural$ and $\diamondsuit$, respectively. 
    The symbols $\natural$ and $\diamondsuit$ identify measurements assigned to the small- and large-bandwidth scintillation components, respectively, and included in the corresponding weighted averages.
    The weighted averages are shown at the bottom, with formal fitting errors that exclude epoch-to-epoch scatter.
    For observations with two resolved bandwidth components, the listed $\Delta t_d$ is an effective timescale obtained from a single fit to the time-lag ACF.
    Data in gray denotes values derived from a single valid observation, which may carry significant uncertainty. Parentheses give fitting uncertainties in the corresponding last digits.}
    \label{tab:M13_td_taud}
    \setlength{\tabcolsep}{0pt}      
    \begin{tabular*}{\linewidth}{@{\extracolsep{\fill}}cccccccccc}
        \toprule
        Date & Frequency & \multicolumn{2}{c}{M13A} & \multicolumn{2}{c}{M13B} & \multicolumn{2}{c}{M13C} & \multicolumn{2}{c}{M13D} \\
        \cmidrule(lr){3-4} \cmidrule(lr){5-6} \cmidrule(lr){7-8} \cmidrule(lr){9-10}
       &(MHz) & $\Delta \nu_d$ (MHz) & $\Delta t_d$ (min) & $\Delta \nu_d$ (MHz) & $\Delta t_d$ (min) & $\Delta \nu_d$ (MHz) & $\Delta t_d$ (min) & $\Delta \nu_d$ (MHz) & $\Delta t_d$ (min) \\
         \midrule
     \multirow{2}{*}{20190828} & 1300--1450 & $9.73(17)$ & $15.12(15)$ & -- & -- & $13.20(14)^\diamondsuit $ & $13.86(34)$ & -- & -- \\
         & 1050--1150 & $2.48(8)^\natural $ & $6.84(11)$ & $1.14(17)^\natural$ & $7.91(70)$ & $8.93(15)$ & $9.67(42)$ & -- & -- \\
         \addlinespace[5pt]
        \multirow{2}{*}{20210821} & 1300--1450 & $9.81(5)$ & $26.58(15)$ & -- & -- & $6.75(23)$ & $14.24(35)$ & $7.21(48)$ & $19.30(65)$ \\
         & 1050--1150 & $2.77(25)^\natural $ & $14.08(64)$ & $0.83(10)^\natural$ & $6.75(48)$ & $7.56(18)$ & $9.79(16)$ & $4.09(29)^\natural $ & $14.85(50)$ \\
         \addlinespace[5pt]
        \multirow{2}{*}{20211012} & 1300--1450 & $3.17(62)$ & $13.97(291)$ & -- & -- & $6.44(8)$ & $15.27(35)$ & -- & -- \\
         & 1050--1150 & $8.11(8)$ & $16.06(20)$ & $0.99(10)^\natural$ & $7.49(44)$ & $3.04(8)^\natural $ & $8.32(29)$ & -- & -- \\
         \addlinespace[5pt]
        \multirow{2}{*}{20220720} & 1300--1450 & $4.40(58)$ & $20.52(114)$ & -- & -- & $1.38(13)^\natural $ & $13.13(42)$ & $8.65(50)$ & $15.91(46)$ \\
         & 1050--1150 & $12.78(15)$ & $16.96(28)$ & -- & -- & $1.40(8)^\natural $ & $12.39(32)$ & $2.37(17)$ & $13.44(672)$ \\
         \addlinespace[5pt]
        \multirow{2}{*}{20230228} & 1300--1450 & $22.89(26)^\diamondsuit $ & $25.87(42)$ & $3.37(51)^\natural$ & $13.29(316)$ & $5.91(64)^\natural $ & $18.49(194)$ & -- & -- \\
         & 1050--1150 & $5.63(2)$ & $14.56(27)$ & $1.12(10)^\natural$ & $15.06(57)$ & $7.32(16)$ & $21.69 (49)$ & -- & -- \\
         \addlinespace[5pt]
        \multirow{2}{*}{20230423} & 1300--1450 & $15.32(41)^\diamondsuit $ & $33.28(71)$ & $2.71(41)^\natural$ & $20.00(223)$ & $1.27(27)^\natural $ & $15.42(362)$ & $5.90(48)$ & $23.41(343)$ \\
         & 1050--1150 & $12.23(30)^\diamondsuit $ & $20.83(46)$ & $2.29(40)^\natural$ & $11.05(130)$ & $1.38(35)^\natural $ & $8.74(95)$ & $2.13(23)^\natural $ & $13.87(135)$ \\
         \addlinespace[5pt]
        \multirow{2}{*}{20230723} & 1300--1450 & $3.01(29)^\natural $ & $18.01(359)$ & $2.30(27)^\natural$ & $11.88(65)$ & $5.59(20)$ & $14.50(47)$ & -- & -- \\
         & 1050--1150 & $5.74(2)$ & $13.02(12)$ & $2.14(6)^\natural$ & $9.38(37)$ & -- & -- & -- & -- \\
         \addlinespace[5pt]
        \multirow{3}{*}{20240723} & \multirow{1.8}{*}{1300--1450} & $2.73(53)^\natural $ & \multirow{1.8}{*}{$21.77(28)$} & \multirow{1.8}{*}{--} & \multirow{1.8}{*}{--} & \multirow{1.8}{*}{$17.17(26)^\diamondsuit $ } & \multirow{1.8}{*}{$11.48(39)$} & $2.51(63)^\natural $ & \multirow{1.8}{*}{$16.08(42)$} \\
        \addlinespace[-3.5pt]
         & & $38.08(275)^\diamondsuit $ & & & & & & $31.96(215)^\diamondsuit $ &  \\
         & 1050--1150 & $3.49(11)^\natural $ & $17.82(8)$ & -- & -- & $1.40(28)$ & $9.75(208)$ & $0.80(21)^\natural $ & $8.12(175)$ \\
         \addlinespace[5pt]
        \multirow{2}{*}{20240830} & 1300--1450 & $5.88(52)$ & $24.51(123)$ & -- & -- & $16.27(18)^\diamondsuit $ & $29.85(32)$ & $6.29(21)$ & $38.36(70)$ \\
         & 1050--1150 & $4.29(13)$ & $18.94(36)$ & -- & -- & $8.32(4)$ & $20.06(57)$ & $2.95(13)^\natural $ & $19.96(34)$ \\
         \addlinespace[5pt]
        \multirow{2}{*}{20240926} & 1300--1450 & $19.45(9)^\diamondsuit $ & $31.18(32)$ & -- & -- & $23.20(34)^\diamondsuit $ & $25.18(35)$ & -- & -- \\
         & 1050--1150 & $7.76(5)$ & $24.82(38)$ & -- & -- & $4.87(10)$ & $13.10(38)$ & -- & -- \\

    \midrule
    \multirow{2}{*}{$\natural$} & 1300--1450 & $2.95(25)$ & $21.75(28)$ & $2.58(21)$ & $12.55(61)$ & $1.51(12)$ & $13.40(41)$ & \textcolor{black!40}{$2.51(63)$} & \textcolor{black!40}{$16.08(42)$} \\
    & 1050--1150 & $2.83(6)$ & $14.02(6)$ & $1.52(4)$ & $9.13(21)$ & $2.20(6)$ & $10.09(21)$ & $2.50(9)$ & $17.92(27)$ \\
    \addlinespace[5pt]
    \multirow{2}{*}{$\diamondsuit$} & 1300--1450 & $19.65(8)$ & $26.34(18)$ & -- & -- & $15.48(10)$ & $20.89(17)$ & \textcolor{black!40}{$31.96(215)$} & \textcolor{black!40}{$16.08(42)$} \\
    & 1050--1150 & \textcolor{black!40}{$12.23(30)$} & \textcolor{black!40}{$20.83(46)$} & -- & -- & -- & -- & -- & -- \\
    \bottomrule
    \end{tabular*}
\end{table*}

To derive physically meaningful characteristic scales, we must account for the dynamic weighting of the dual scintillation modes across different epochs. 
Although these two modes physically coexist in the ISM, dynamic spectra exhibit a single dominant mode during certain observing epochs.
Parameters extracted when either the small/large-bandwidth mode dominates accurately reflect the physical properties of the corresponding scale. 
However, directly incorporating measurements from a mixed co-dominant state into the average statistics would introduce large uncertainties.

Consequently, guided by the dynamic spectra morphologies in Figure~\ref{fig:M13_results}, we filter the observations in Table~\ref{tab:M13_td_taud}, retaining only epochs with a clear dominant mechanism.
Results dominated by small-bandwidth and large-bandwidth modes are denoted by $\natural$ and $\diamondsuit$, respectively.
To ensure quantitative accuracy, unmarked data are excluded from the calculation of typical scintillation parameters.
The final weighted statistical averages are presented at the bottom of Table~\ref{tab:M13_td_taud}. 
M13B shows no distinct large-bandwidth modes, so its statistics incorporate all valid observations. 
Values highlighted in gray indicate that only a single observation meets the criteria for the weighted average calculation, implying potentially large uncertainties.

%Notably, M13B shows no distinct large-bandwidth modes, so its statistics incorporate all valid observations. 
%For M13D, a large-bandwidth mode with significant errors is resolved only on 20240723. 
%Due to this lack of statistical significance, we currently exclude its large-bandwidth mode effects from our quantitative analysis.
%The final statistical results are presented in the last two rows of Table~\ref{tab:M13_td_taud}.

For the small-bandwidth scintillation mode, the %consistent 
similar scintillation bandwidths ($\Delta \nu_d$) among M13A, M13B, M13C, and M13D %indicate 
suggest that the background density fluctuations responsible for diffraction transversally span the LoSs toward all four pulsars.
Their scintillation timescales ($\Delta t_d$) vary considerably, likely due to two factors. 
%First, statistical sampling limitations introduce large random errors, as a single 1.5-hour observation is somewhat short for full speckle sampling ($4 \cdot \Delta t_d \approx 40 - 70$\,min).
First, individual observations typically sample no more than two scintles along the time axis, limiting statistical sampling and potentially increasing the scatter in the measured timescales.
Second, binary orbital dynamics modulate the observations. 
Since $\Delta t_d\propto1/V_\mathrm{eff}$, the orbital motions of the binaries M13B and M13D \citep[orbital periods of 1.26 and 0.59 days, respectively,][]{Wang20.M13pos} modify their effective transverse velocities relative to the scattering screen.
For the large-bandwidth scintillation mode, M13A and M13C show consistent characteristic timescales and bandwidths. 
Because this mode spans a substantial fraction of the 150\,MHz sub-band (up to $\sim$21--25\% for M13A and M13D on 20240723), the finite-band effect of the adopted normalization likely biases its fitted widths low. Correcting for this bias would further widen the scale separation between the two modes without affecting the identification of this component across LoSs.

We detect clearly resolved signatures of a scintillation arc in the secondary spectrum of M13C for the first time (see the bottom panel of Figure~\ref{fig:M13_results}). 
Although arc structures are not detected in every observation epoch, the scintillation arc curvatures of both M13A and M13C remain consistent at $\eta \approx 0.1$\,s$^{3}$ across the various observation dates when arcs are detected.
%Notably, we detect faint yet discernible signatures of a scintillation arc in the secondary spectrum of M13C for the first time (see the right panel of Figure~\ref{fig:M13_results}). 
%While SNR limitations prevent clear arc detections in every epoch, whenever visible, both M13A and M13C exhibit parabolic arcs with a strikingly consistent curvature of $\eta \approx 0.1$\,s$^{3}$ across various dates. 
%This demonstrates that the transverse extent of the foreground scattering screen must encompass both pulsars. 
This supports the interpretation that the foreground scattering screen encompasses both pulsars.
After scaling to the observation frequency, this curvature is consistent with the 1100\,MHz measurements of M13A by \cite{Zhangdd23} from four observing epochs (MJD 58397, 58685, 58723, and 58740).

We find that the presence of clear scintillation arcs in the secondary spectra is invariably accompanied by significant ``large patches'' in the dynamic spectra. 
M13B shows no clearly resolved large-bandwidth component in our data, whereas such a component is resolved in M13D only at a single epoch.
%Theoretically, dual scintillation scales should produce two arcs with different curvatures. However, we detect only one.
We postulate that the %undetected, presumably flatter component 
large-bandwidth scintillation component
corresponds to large-scale refractive structures, which primarily concentrate power in the central region of the secondary spectrum.
Physically, the lensing ``gain'' introduced by large-scale refraction enhances the local SNR, allowing the faint small-scale interference cross-terms, which would otherwise be buried in the noise floor, to emerge above the detection threshold.
%This mechanism naturally explains why it is exceedingly difficult to extract valid arc structures from the observations of M13B and M13D, which lack such large-scale lensing gain.
This mechanism explains the extreme difficulty in extracting valid arc structures for M13B and M13D.
%, which lack such large-bandwidth scintillation mode. 
%M13B shows no clearly resolved large-bandwidth component in our data, whereas such a component is resolved in M13D only at a limited number of epochs.
Furthermore, these observations suggest that the detected scintillation arcs, consistent with those reported by \cite{Zhangdd23}, are associated with the small-bandwidth scintillation mode.
Given that only a single arc is clearly resolved, we consider this association a plausible interpretation.

The spatial distribution of the pulsars allows us to geometrically constrain these transverse physical scales. 
%M13A and M13C (with an angular separation of $12.35''$) consistently exhibit similar large-scale features over long timescales, whereas the more distant M13D (separated by $30.47''$ from M13C) also exhibits this feature during a specific observing epoch.
%Adopting a scattering screen distance of 6.4\,kpc \citep{Zhangdd23}, the transverse physical scale of this dense plasma lensing structure is constrained to be between 0.38 and 0.95\,pc. 
%In contrast, the small-scale background turbulence spans a much broader region encompassing all four pulsars (with a maximum angular separation of $92.92''$ between M13B and M13D), establishing a robust lower limit of 2.9\,pc for its transverse extent.
%We adopt the 6.7\,kpc scattering screen distance derived by \cite{Zhangdd23}. The maximum intra-cluster angular separation is $92.92''$, based on M13B and M13D coordinates. These parameters establish a lower limit of 3.02\,pc on the transverse physical extent of the structures responsible for the small-bandwidth scintillation mode.
%\q{Similar small-bandwidth scintillation is detected across all four pulsars up to a maximum separation of $92.92''$ (between M13B and M13D). 
%Attributing this mode to a common foreground structure implies }a lower limit of 3.02\,pc on its transverse extent at the 6.7\,kpc screen distance derived by \cite{Zhangdd23}.
Based on the consistent arc curvatures of M13A and M13C and the similar small-bandwidth scintillation across all four pulsars, we attribute this mode to a common foreground structure. 
For the $92.92''$ maximum separation (between M13B and M13D) and the 6.7\,kpc screen distance derived by \cite{Zhangdd23}, this implies a transverse extent of at least 3.02\,pc.
M13A and M13C ($12.35''$ apart) exhibit a comparable large-bandwidth scintillation mode, which is also observed in the more distant M13D ($30.47''$ from M13C) at specific epochs. 
Consequently, the dense plasma structure driving the large-bandwidth scintillation mode possesses a transverse angular scale exceeding $12.35''$, and possibly extending beyond $30.47''$.

\subsection{M15} 
\label{subsec:M15}

\begin{figure*}[t!]
    \centering
	\includegraphics[width=0.65\linewidth]{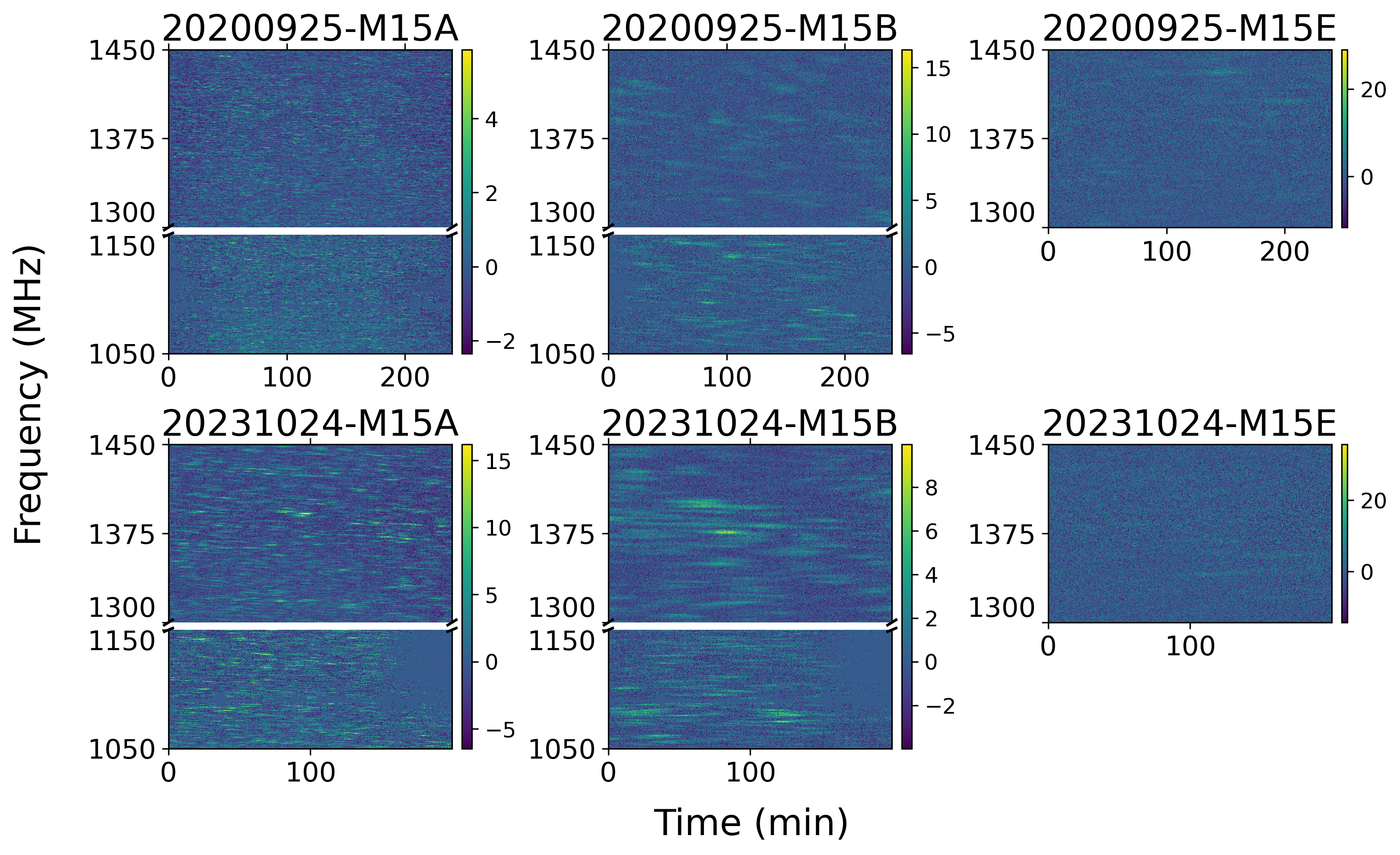} \\
	\includegraphics[width=0.65\linewidth]{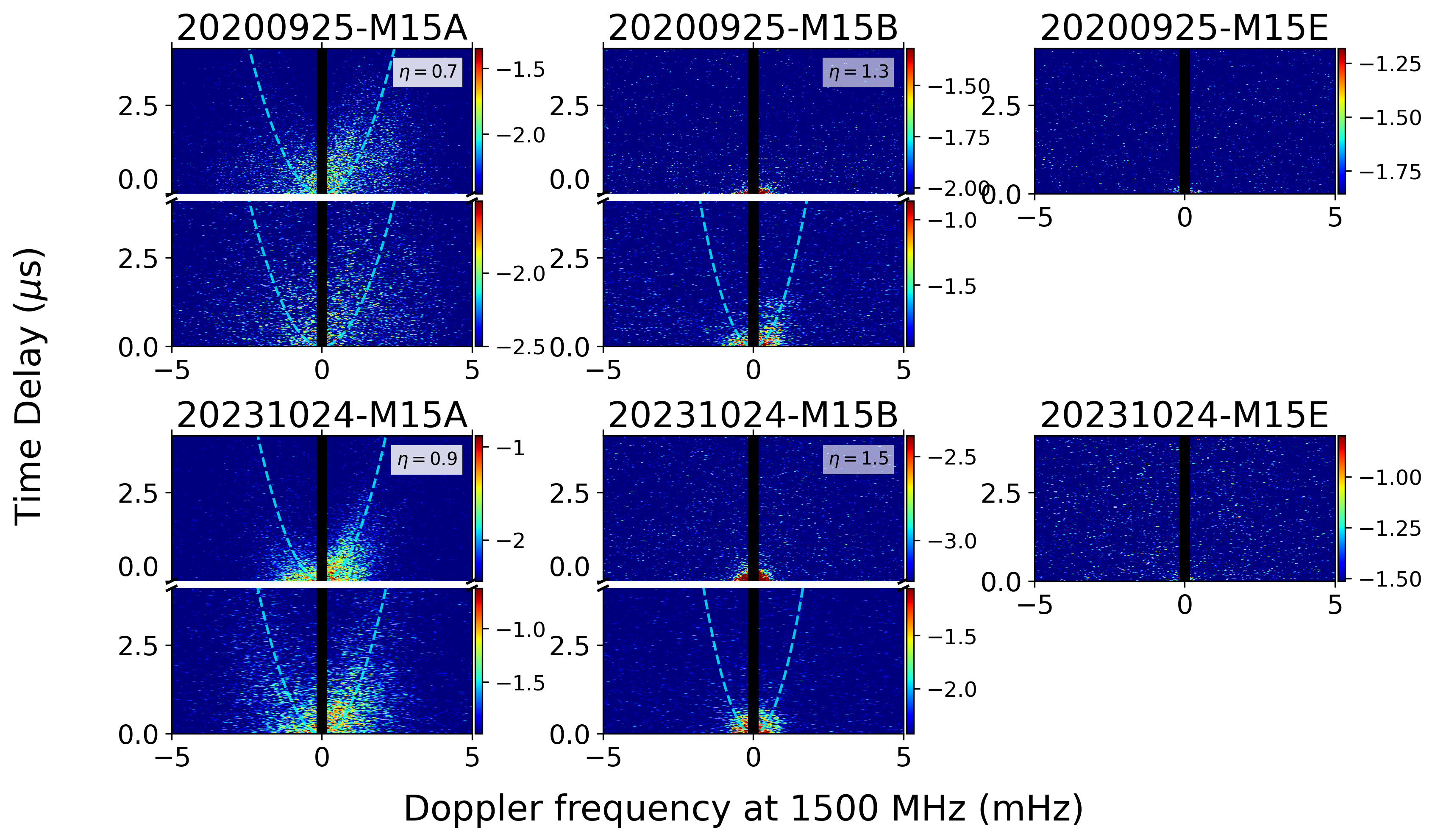}
	\caption{Dynamic spectra (Top) and secondary spectra (Bottom) of M15A, M15B, and M15E on 20200925 and 20231024. Axis and color-bar definitions are as in Figure~\ref{fig:M5_results}. Complete dynamic and secondary spectra for the remaining epochs are presented in Appendix~\ref{B}.
	All three pulsars exhibit narrow scintillation bandwidths and similar fine-scale scintillation patterns. A scintillation arc is detected in M15B for the first time. Diffuse power around the main arc of M15A suggests inhomogeneous scattering material along its LoS.}
	\label{fig:M15_results}
\end{figure*}

M15 (NGC 7078) is a classic core-collapsed globular cluster \citep{Harris96}, located at a distance of approximately 10.71\,kpc from Earth. 
We select four isolated pulsars (M15A, M15B, M15D, and M15E) for this study, which rules out any modulation effects induced by binary orbital motion.
The top panels of Figure~\ref{fig:M15_results} present the dynamic spectra of pulsars M15A, M15B, and M15E, all of which exhibit fine and narrow scintillation speckles.

\begin{table*}[t!]
    \centering
    \caption{Measured scintillation parameters of pulsars in the globular cluster M15. Weighted averages are shown at the bottom, with formal fitting errors that exclude epoch-to-epoch scatter. Parentheses give fitting uncertainties in the corresponding last digits.}
    \label{tab:M15_td_taud}
    \setlength{\tabcolsep}{0pt}      
    \begin{tabular*}{\linewidth}{@{\extracolsep{\fill}}cccccccc}
        \toprule
        Date & Frequency & \multicolumn{2}{c}{M15A} & \multicolumn{2}{c}{M15B} & \multicolumn{2}{c}{M15E} \\
        \cmidrule(lr){3-4} \cmidrule(lr){5-6} \cmidrule(lr){7-8} 
       &(MHz) & $\Delta \nu_d$ (MHz) & $\Delta t_d$ (min) & $\Delta \nu_d$ (MHz) & $\Delta t_d$ (min) & $\Delta \nu_d$ (MHz) & $\Delta t_d$ (min) \\
         \midrule
    \multirow{2}{*}{20191109} 
    & 1300--1450 & $0.16(1)$ & $1.71(16)$ & $0.89(14)$ & $7.80(44)$ & -- & -- \\
    & 1050--1150 & $0.15(1)$ & $1.45(12)$ & $0.52(11)$ & $5.69(30)$ & -- & -- \\
    \addlinespace[5pt]
    \multirow{2}{*}{20200902} 
    & 1300--1450 & $0.22(11)$ & $1.61(18)$ & $0.20(10)$ & $7.86(90)$ & -- & -- \\
    & 1050--1150 & $0.22(1)$ & $1.28(13)$ & $0.51(25)$ & $6.91(54)$ & -- & -- \\
    \addlinespace[5pt]
    \multirow{2}{*}{20200925} 
    & 1300--1450 & $0.20(10)$ & $1.57(19)$ & $1.14(17)$ & $7.18(42)$ & $0.73(18)$ & $13.07(91)$ \\
    & 1050--1150 & $0.23(11)$ & $1.30(13)$ & $0.80(14)$ & $5.34(26)$ & -- & -- \\
    \addlinespace[5pt]
    \multirow{2}{*}{20201221} 
    & 1300--1450 & $0.24(12)$ & $2.78(19)$ & $0.31(15)$ & $14.37(60)$ & -- & -- \\
    & 1050--1150 & $0.27(14)$ & $2.33(10)$ & $0.31(16)$ & $10.64(39)$ & -- & -- \\
    \addlinespace[5pt]
    \multirow{2}{*}{20221119} 
    & 1300--1450 & $0.31(15)$ & $1.90(15)$ & $0.33(17)$ & $11.32(109)$ & -- & -- \\
    & 1050--1150 & $0.25(13)$ & $1.57(8)$ & $0.31(16)$ & $9.06(107)$ & -- & -- \\
    \addlinespace[5pt]
    \multirow{2}{*}{20221220} 
    & 1300--1450 & $0.41(10)$ & $2.73(17)$ & $0.61(9)$ & $12.67(48)$ & -- & -- \\
    & 1050--1150 & $0.30(15)$ & $2.14(12)$ & $0.69(17)$ & $9.39(32)$ & -- & -- \\
    \addlinespace[5pt]
    \multirow{2}{*}{20230120} 
    & 1300--1450 & $0.26(13)$ & $2.88(23)$ & $0.86(13)$ & $16.28(72)$ & -- & -- \\
    & 1050--1150 & $0.26(13)$ & $2.36(13)$ & $0.73(18)$ & $11.48(88)$ & -- & -- \\
    \addlinespace[5pt]
    \multirow{2}{*}{20230715} 
    & 1300--1450 & $0.21(4)$ & $1.94(20)$ & $0.93(9)$ & $7.69(198)$ & -- & -- \\
    & 1050--1150 & $0.14(7)$ & $1.42(12)$ & $0.44(8)$ & $6.58(34)$ & -- & -- \\
    \addlinespace[5pt]
    \multirow{2}{*}{20231024} 
    & 1300--1450 & $0.40(7)$ & $3.23(21)$ & $1.74(7)$ & $16.10(35)$ & $0.59(22)$ & $7.90(109)$ \\
    & 1050--1150 & $0.28(14)$ & $2.15(17)$ & $0.78(8)$ & $8.00(25)$ & -- & -- \\
    \addlinespace[5pt]
    \multirow{2}{*}{20231206} 
    & 1300--1450 & $0.35(8)$ & $4.62(22)$ & -- & -- & -- & -- \\
    & 1050--1150 & $0.26(13)$ & $3.00(19)$ & $0.81(27)$ & $6.39(50)$ & $0.37(12)$ & $3.79(61)$ \\
    \addlinespace[5pt]
    \multirow{2}{*}{20231219} 
    & 1300--1450 & $0.43(7)$ & $5.46(17)$ & $0.64(10)$ & $12.37(63)$ & -- & -- \\
    & 1050--1150 & $0.29(15)$ & $3.14(15)$ & $0.47(20)$ & $10.07(30)$ & $0.47(13)$ & $7.90(146)$ \\
    \addlinespace[5pt]
    \multirow{2}{*}{20241027} 
    & 1300--1450 & $0.51(5)$ & $5.19(27)$ & $0.58(13)$ & $17.53(42)$ & -- & -- \\
    & 1050--1150 & $0.29(11)$ & $3.61(22)$ & $0.59(18)$ & $8.74(30)$ & -- & -- \\
    \midrule
     & 1300--1450 & $0.19(1)$ & $2.79(5)$ & $0.88(3)$ & $12.72(16)$ & $0.67(14)$ & $10.95(70)$  \\
     & 1050--1150 & $0.19(1)$ & $1.94(4)$ & $0.58(4)$ & $7.80(10)$ & $0.42(9)$ & $4.40(56)$  \\

    \bottomrule
    \end{tabular*}
\end{table*}

The 2D ACF analysis in Table~\ref{tab:M15_td_taud} indicates that pulsars M15A, M15B, and M15E undergo strong scattering, exhibiting narrow scintillation bandwidths ($\Delta \nu_d$). 
Although we retain FAST's highest original frequency resolution of 0.12 MHz, the effective correlation signals typically cover only 1 to 2 channels. 
This implies that the true frequency decorrelation scale approaches or falls below the instrumental resolution limit. Consequently, the measured values in the table are likely systematically overestimated.

Pulsar M15D achieves high observational SNR in certain epochs (Table~\ref{tab:snr}) and is located at a very close projected distance ($\sim 1.56''$) to M15A. 
While M15A exhibits narrow scintillation speckles, no similar structures are resolved in the dynamic spectra of M15D. 
We propose two physical hypotheses for this absence. 
First, the LoS to M15D bypasses the dense medium responsible for the strong scattering, placing it in a weak scattering regime. 
Second, the scattering toward M15D is comparable to or stronger than that of M15A. This renders its true characteristic bandwidth much smaller than the channel width, washing out the fine scintillation structures due to instrumental smoothing.

The scintillation timescale ($\Delta t_d$), which is less susceptible to instrumental resolution limits, provides a %more robust physical diagnostic. 
useful complementary diagnostic.
The $\Delta t_d$ of M15A is shorter than those of M15B and M15E.
For similar effective transverse velocities and scattering geometries, the shorter scintillation timescale of M15A implies a smaller spatial coherence scale of its diffraction pattern. 
This supports stronger scattering along the LoS toward M15A than toward M15B and M15E, which lie at larger projected distances from the cluster center.

Secondary spectrum analysis indicates (the bottom panels of Figure~\ref{fig:M15_results}) that in the observation epochs overlapping with \cite{Zhangdd23} (MJDs 59095, 59118, and 59204), the frequency normalized arc curvature of M15A is higher than their results. 
The power distribution near the primary arc of M15A is relatively diffuse, potentially resulting from the interference among scattered image components generated by %local scattering substructures 
substructures in the scattering material along the LoS to M15A
to form unresolved inverted arclets. 
This complex power distribution makes the curvature estimation more susceptible to the fitting method and region selection. Such sensitivity likely explains why our measured values are slightly higher than the results in \cite{Zhangdd23}. 
Nevertheless, our results show curvature variations among epochs, consistent with the interpretation of a relatively close foreground scattering screen modulated by the orbital motion of the Earth.
Based on the curvature evolution, \cite{Zhangdd23} infer that this screen is located at a distance of about $1.3$ kpc from the Earth. 
%Under the premise that the effective transverse velocities $V_{\rm eff}$ of different LoSs are approximately the same, the significantly shorter scintillation timescale of M15A means that its diffraction pattern has a smaller spatial coherence scale. This indicates that the scattering along the LoS towards M15A is stronger than that towards M15B and M15E 
%in the cluster outskirts.
%at larger projected distances from the cluster center.

%\q{For comparable effective transverse velocities and scattering geometries, the shorter scintillation timescale of M15A implies a smaller spatial coherence scale of its diffraction pattern. 
%This supports stronger scattering along the LoS toward M15A than toward M15B and M15E, which lie at larger projected distances from the cluster center.
%Differences in screen geometry and effective transverse velocity may also contribute to the timescale contrast.}

%We resolve a scintillation arc structure in the low-frequency observing band of M15B for the first time. 
We resolve a scintillation arc structure in M15B for the first time.
However, the current data cannot statistically confirm whether M15A and M15B share a consistent curvature and a common foreground scattering screen. Several observational constraints limit this comparison. M15B suffers from low SNR and a scarcity of valid epochs. 
Additionally, energy dispersion introduces measurement uncertainties for the curvature of M15A. The exact spatial correlation of scattering strengths 
%between the core and the outskirt regions of M15 
across these adjacent LoSs
requires future higher-sensitivity observations for verification.

\section{Conclusions}
\label{sec:conclusion}

We conducted a systematic scintillation study of all globular cluster datasets accessible to the FAST telescope, from which we selected M5, M13, and M15 for detailed analysis.
%We presented a systematic scintillation study of pulsars in the globular clusters M5, M13, and M15 using the FAST telescope, 
Capitalizing on pulsars in these clusters as a natural grid of multiple LoSs for spatial sampling, we compared their characteristic scintillation parameters and secondary spectra. 
%Capitalizing on these pulsars as a natural grid of multiple LoS for spatial sampling. 
%We compared the characteristic scintillation parameters and secondary spectra among pulsars in the same cluster. 
Combined with their projected angular separations, these comparisons placed tight constraints on the transverse scales and internal structure of the foreground ISM.

We discovered scintillation arcs for the first time in the secondary spectra of M5B, M5E, M13C, and M15B. 
Curvature comparisons demonstrated consistency between M5B/E and M5A/C, as well as between M13C and M13A. 
These results supported that multiple pulsars within the same globular cluster are dominated by a single foreground scattering screen at a common distance.

Based on the maximum angular separation ($49.48''$) among the four pulsars in the globular cluster M5, we derived a lower limit of approximately 0.96\,pc for the transverse physical scale of the scattering screen along this LoS. 
The differences in scintillation bandwidths among these pulsars suggested substantial transverse variations in electron density fluctuation strength on sub-parsec scales.
Furthermore, the inverted arclets detected in the secondary spectrum of M5A suggested that this dominant scattering screen contained localized, compact substructures, likely originating from plasma filaments or dense clumps of electron density fluctuations.

We uncovered a dual-scale scintillation structure in the ISM toward M13, decoupling the narrow small-bandwidth scintillation component from the broader large-bandwidth mode. 
%Our results established a lower limit of $92.92''$ (3.02\,pc physically) on the angular scale of the background density fluctuation responsible for the small-bandwidth scintillation. 
%Our results \q{imply} a lower limit of $92.92''$ (3.02,pc physically) on the transverse scale of the background density fluctuations responsible for the small-bandwidth scintillation.
Assuming a common origin, the similar small-bandwidth scintillation detected toward all four pulsars implies a lower limit of $92.92''$ (3.02\,pc physically) on the transverse scale of the background density fluctuations responsible for it.
In contrast, the transverse angular scale of the plasma structures driving the large-bandwidth scintillation patterns was constrained to at least $12.35''$, potentially extending beyond $30.47''$ during some epochs.
%Our results constrain the transverse angular scale of the medium responsible for the large-scale scintillation to a range of $12.35''$ to $30.47''$, while establishing a lower limit of $92.92''$ for the transverse scale of the structure driving the small-scale scintillation.

The scintillation bandwidths of M15A, M15B, and M15E were all on the sub-MHz order. 
%For M15D, located in the cluster core, its intrinsic characteristic bandwidth has likely fallen below the frequency resolution limit of the FAST telescope. 
For M15D, located in the cluster core, the absence of resolved scintillation structure was consistent with either weak scattering or strong scattering with a characteristic bandwidth below FAST's frequency resolution.
%The short scintillation timescale of M15A implied that it undergoes more intense local scattering along its LoS compared to the 
%outlying pulsars (M15B and M15E).
%pulsars located at larger projected distances from the cluster center (M15B and M15E).
The shorter scintillation timescale of M15A suggested stronger scattering along its LoS than toward M15B and M15E.

We demonstrated the viability of constraining transverse scales of scattering screens using closely spaced pulsar systems, highlighting the potential of pulsar arrays as multi-sightline probes to decipher fine ISM structures. 
With the continuous enrichment of observational data, this multi-sightline approach can expand beyond globular clusters. 
By identifying pulsar pairs with small angular separations or open cluster pulsars in dense regions like the Galactic plane, one can
%we aim to 
establish a multi-sightline scintillation monitoring network, facilitating a systematic survey of the ISM's microscopic structures along various directions.

%% Please use the acknowledgment and contribution environments. This will 
%% be anonomyized when the "anonymous" style option is used. 
\begin{acknowledgments}
This work was supported by the National Natural Science Foundation of China (NSFC) under grant No. 12588202.
Additional support was provided by NSFC under grant No. 12373025.
%We are grateful to the referee for valuable comments and constructive suggestions. 
Q.H. and Y.H. are supported by Scientific Research and Innovation Project of Postgraduate Students in the Academic Degree of Yunnan University and the Project of Yunnan Provincial Department of Education Science Research Fund (grant No. KC252513932).
This work made use of the data from the Five-hundred-meter Aperture Spherical radio Telescope (FAST). FAST is a Chinese national mega-science facility, operated by National Astronomical Observatories, Chinese Academy of Sciences. 
We thank Baoda Li for assistance with the data processing of globular cluster pulsars.
ChatGPT-5.6 and Gemini-3.1 were used to refine the manuscript to improve language clarity. All AI-assisted text was reviewed and edited by the authors, who take full responsibility for the final content.
Di Li acknowledges support from the New Cornerstone Foundation.
\end{acknowledgments}

\appendix
\section{Scintillation Arc Curvature Fitting}
\label{A}

We extract narrow slices in the positive delay region of the secondary spectrum to obtain linear power profiles along the Doppler frequency ($f_D$) axis.
After masking the power near zero Doppler frequency, we apply background subtraction and smoothing to the profiles. 
%We fit the power distributions on the positive and negative Doppler sides using two Gaussian components. 
%We retain only the components with amplitudes exceeding 3 times the estimated background noise, peak positions located outside the masked region, and peak positions that do not reach the fitting boundaries. Within the specified delay and Doppler ranges, we fit the arc curvature using the equation $\tau = \eta f_D^2$.
%\q{We perform this fit in the form $|f_D|=\beta\sqrt{\tau}$, with $\eta=\beta^{-2}$ and relative weights proportional to $\tau/\sigma^2$, where $\sigma$ is the fitted Gaussian width. The curvature uncertainty combines the propagated residual-based fitting uncertainty and, when both branches yield separate fits, half their curvature difference in quadrature.}
We then fit the power distributions on the positive and negative Doppler branches using separate Gaussian components, retaining only those with amplitudes exceeding three times the background noise, peak positions situated outside the masked zone, and centroid values away from the parameter boundaries. 
Within the selected delay and Doppler ranges, we fit the arc curvature using the linearized relation $|f_D|=\beta\sqrt{\tau}$, yielding $\eta=\beta^{-2}$. We weight the fit by $\tau/\sigma^2$, where $\sigma$ is the fitted Gaussian width, while the formal centroid standard errors from the covariance matrix are retained as diagnostics rather than fitting weights. The curvature uncertainty combines the propagated residual-based fitting error and, when both branches yield separate fits, half their curvature difference in quadrature. 

%Each data point represents the fitted Gaussian peak position in the corresponding delay slice,
%The error bars denote the $\pm 1 \sigma$ width of the Gaussian component. 
%When plotting the fitted parabolas, data points indicate the peak positions of the selected Gaussian components and the bars represent their $\pm 1\sigma$ widths.
For observations yielding valid curvatures in both frequency bands, the main text uses their arithmetic mean to plot the reference parabolas. 
%These parabolas primarily serve to compare the curvature consistency among different pulsars. 
%Figure~\ref{fig:arc_fitting} presents the independent fitting results for each frequency band. 
All measured curvature values and associated parameters are summarized in Table~\ref{tab:arc_curvatures}.
Certain observations yield valid peak positions only on a single side or within a limited delay range, providing relatively limited curvature constraints.

\begin{table*}[h!]
    \renewcommand{\thetable}{A1}
    \centering
    \caption{Scintillation arc curvatures for pulsars in M5, M13, and M15.
    All values of $\eta$ and their quoted fitting uncertainties are in $\mathrm{s}^{3}$ and refer to 1500\,MHz. Parentheses give fitting uncertainties in the corresponding last digits. 
    %A dash denotes a band without a reported curvature fit in Figure~\ref{fig:arc_fitting}.
    }
    \label{tab:arc_curvatures}
    \footnotesize
    \setlength{\tabcolsep}{0pt}
    \renewcommand{\arraystretch}{1.08}
    \begin{minipage}[t]{0.49\textwidth}
        \vspace{0pt}
        \centering
        \begin{tabular*}{\linewidth}{@{\extracolsep{\fill}}cccccc}
            \toprule
            \multicolumn{6}{c}{M5} \\
            \midrule
            Date & Frequency & \multicolumn{4}{c}{$\eta_{1500}$ ($\mathrm{s}^{3}$)} \\
            & (MHz) & M5A & M5B & M5C & M5E \\
            \midrule
            \multirow{2}{*}{20191211} & 1300--1450 & -- & $0.14(1)$ & -- & -- \\
             & 1050--1150 & $0.13(1)$ & $0.16(3)$ & -- & -- \\
            \multirow{2}{*}{20200106} & 1300--1450 & $0.14(2)$ & -- & $0.11(1)$ & -- \\
             & 1050--1150 & $0.09(4)$ & -- & $0.09(1)$ & -- \\
            \multirow{2}{*}{20220205} & 1300--1450 & $0.09(1)$ & -- & -- & -- \\
             & 1050--1150 & $0.08(1)$ & -- & $0.09(1)$ & -- \\
            \multirow{2}{*}{20220207} & 1300--1450 & $0.12(3)$ & -- & -- & -- \\
             & 1050--1150 & $0.10(2)$ & -- & -- & -- \\
            \multirow{2}{*}{20220211} & 1300--1450 & $0.08(4)$ & -- & -- & -- \\
             & 1050--1150 & $0.10(5)$ & -- & -- & -- \\
            \multirow{2}{*}{20220216} & 1300--1450 & $0.09(3)$ & -- & -- & $0.10(1)$ \\
             & 1050--1150 & $0.12(4)$ & -- & $0.10(3)$ & $0.10(3)$ \\
            \multirow{2}{*}{20230820} & 1300--1450 & $0.09(4)$ & -- & -- & -- \\
             & 1050--1150 & $0.14(2)$ & -- & -- & -- \\
            \bottomrule
        \end{tabular*}

        \medskip
        \begin{tabular*}{\linewidth}{@{\extracolsep{\fill}}cccccc}
            \toprule
            \multicolumn{6}{c}{M13} \\
            \midrule
            Date & Frequency & \multicolumn{4}{c}{$\eta_{1500}$ ($\mathrm{s}^{3}$)} \\
            & (MHz) & M13A & M13B & M13C & M13D \\
            \midrule
            \multirow{2}{*}{20190828} & 1300--1450 & $0.11(2)$ & -- & $0.12(2)$ & --  \\
             & 1050--1150 & $0.11(1)$ & -- & -- & -- \\
            \multirow{2}{*}{20211012} & 1300--1450 & -- & -- & $0.10(2)$ & --  \\
             & 1050--1150 & -- & -- & -- & -- \\
            \multirow{2}{*}{20240723} & 1300--1450 & $0.13(3)$ & -- & -- & --  \\
             & 1050--1150 & $0.10(2)$ & -- & -- & --  \\
            \bottomrule
        \end{tabular*}
    \end{minipage}\hfill
    \begin{minipage}[t]{0.49\textwidth}
        \vspace{0pt}
        \centering
        \begin{tabular*}{\linewidth}{@{\extracolsep{\fill}}cccccc}
            \toprule
            \multicolumn{6}{c}{M15} \\
            \midrule
            Date & Frequency & \multicolumn{4}{c}{$\eta_{1500}$ ($\mathrm{s}^{3}$)} \\
            & (MHz) & M15A & M15B & M15D & M15E \\
            \midrule
            \multirow{2}{*}{20191109} & 1300--1450 & $0.75(19)$ & -- & -- & --   \\
             & 1050--1150 & $0.88(32)$ & -- & -- & --  \\
            \multirow{2}{*}{20200902} & 1300--1450 & $0.53(20)$ & -- & -- & -- \\
             & 1050--1150 & $0.62(31)$ & -- & -- & --  \\
            \multirow{2}{*}{20200925} & 1300--1450 & $0.77(8)$ & -- & -- & --  \\
             & 1050--1150 & $0.55(14)$ & $1.32(12)$ & -- & --  \\
            \multirow{2}{*}{20201221} & 1300--1450 & $1.41(26)$ & -- & -- & -- \\
             & 1050--1150 & $1.46(84)$ & -- & -- & --  \\
            \multirow{2}{*}{20221119} & 1300--1450 & $0.93(7)$ & -- & -- & --  \\
             & 1050--1150 & $0.92(12)$ & -- & -- & -- \\
            \multirow{2}{*}{20221220} & 1300--1450 & $1.11(2)$ & -- & -- & -- \\
             & 1050--1150 & $0.95(8)$ & -- & -- & -- \\
            \multirow{2}{*}{20230120} & 1300--1450 & $1.54(75)$ & -- & -- & -- \\
             & 1050--1150 & $1.64(59)$ & -- & -- & --   \\
            \multirow{2}{*}{20230715} & 1300--1450 & $0.77(9)$ & $1.65(29)$ & -- & --  \\
             & 1050--1150 & $0.82(21)$ & $1.40(27)$ & -- & --  \\
            \multirow{2}{*}{20231024} & 1300--1450 & $0.99(30)$ & -- & -- & --  \\
             & 1050--1150 & $0.83(28)$ & $1.53(32)$ & -- & --  \\
            \multirow{2}{*}{20231206} & 1300--1450 & $1.44(63)$ & -- & -- & -- \\
             & 1050--1150 & $1.35(17)$ & -- & -- & --  \\
            \multirow{2}{*}{20231219} & 1300--1450 & $1.73(85)$ & -- & -- & --  \\
             & 1050--1150 & $1.59(8)$ & -- & -- & --  \\
            \multirow{2}{*}{20241027} & 1300--1450 & $1.28(12)$ & -- & -- & --   \\
             & 1050--1150 & $1.18(38)$ & -- & -- & --  \\
            \bottomrule
        \end{tabular*}
    \end{minipage}
\end{table*}

\section{Complete Dynamic Spectra and Secondary Spectra}
\label{B}

The complete dynamic and secondary spectra of the pulsars in M5, M13, and M15 across all observing epochs are available at \url{https://zenodo.org/records/24776208}. These figures supplement the representative observations shown in Figures~\ref{fig:M5_results}--\ref{fig:M15_results}.

%\iffalse
%\begin{figure*}[t!]
%    \centering
%    \figurenum{A1}
%    \includegraphics[
%        width=\textwidth,
%        height=\textheight,
%        keepaspectratio
%    ]{new/A1}
%    \caption{Scintillation arc curvature fits. Each group shows the high- and low-frequency results in the upper and lower rows, respectively. The left panels display the secondary spectra overlaid with fitted parabolas, and the right panels show the Gaussian peak positions as a function of delay. Blue points are included in the curvature fit. Gray markers are excluded. Blue curves represent independent fits to each frequency band. All Doppler coordinates are normalized to 1500\,MHz.}
%    \label{fig:arc_fitting}
%\end{figure*}
%\clearpage

%\begin{figure*}[t!]
%    \centering
%    \figurenum{A1}
%    \includegraphics[
%        width=\textwidth,
%        height=\textheight,
%        keepaspectratio
%    ]{new/A2}
%    \caption{Continued.}
%\end{figure*}
%\clearpage

%\begin{figure*}[t!]
%    \centering
%    \figurenum{A1}
%    \includegraphics[
%        width=\textwidth,
%        height=\textheight,
%        keepaspectratio
%    ]{new/A3}
%    \caption{Continued.}
%\end{figure*}
%\clearpage
%\fi

\bibliography{sample7}{}
\bibliographystyle{aasjournalv7}



\end{document}